\documentclass[10pt,conference]{IEEEtran}

\usepackage{cite}
\usepackage{amsmath,amssymb,amsfonts}
\usepackage{graphicx}
\usepackage{textcomp}
\usepackage{xcolor}
\usepackage{array}
\usepackage{booktabs}
\usepackage{multirow}
\usepackage{placeins}
\usepackage{tcolorbox}
\usepackage{url}

\newtcolorbox{rqanswerbox}{
    colback=gray!8,
    colframe=gray!55,
    boxrule=0.35pt,
    arc=1pt,
    left=4pt,
    right=4pt,
    top=3pt,
    bottom=3pt,
    before skip=6pt,
    after skip=6pt
}

\newcommand{\promptfont}{\scriptsize}
\newcommand{\prompttitlefont}{\bfseries\scriptsize}
\newcommand{\promptcaptionfont}{\footnotesize}

\newtcolorbox{promptbox}[1]{
    colback=gray!4,
    colframe=gray!50,
    boxrule=0.35pt,
    arc=1pt,
    title={#1},
    fonttitle=\prompttitlefont,
    fontupper=\promptfont,
    left=4pt,
    right=4pt,
    top=3pt,
    bottom=3pt,
    before skip=5pt,
    after skip=6pt
}

\usepackage{float}
\floatstyle{plain}
\newfloat{prompt}{tb}{lop}
\floatname{prompt}{Prompt}
\makeatletter
\renewcommand\floatc@plain[2]{\setbox\@tempboxa\hbox{{\promptcaptionfont {\@fs@cfont #1:} #2}}%
  \ifdim\wd\@tempboxa>\hsize {\promptcaptionfont {\@fs@cfont #1:} #2\par}%
  \else\hbox to\hsize{\hfil\box\@tempboxa\hfil}\fi}
\makeatother

\usepackage{listings}
\lstdefinestyle{pycode}{
    language=Python,
    basicstyle=\ttfamily\scriptsize,
    commentstyle=\itshape,
    columns=fullflexible,
    keepspaces=true,
    frame=lines,
    framesep=3pt,
    aboveskip=6pt,
    belowskip=8pt,
    captionpos=b,
    numbers=none,
    showstringspaces=false
}
\usepackage[hidelinks]{hyperref}

\begin{document}

\title{The Reliability of Test-Execution Feedback \\
from LLM-Generated Tests in Code Refinement}

\author{\IEEEauthorblockN{Zhenjiang Zhao}
\IEEEauthorblockA{\textit{The University of Electro-Communications} \\
Tokyo, Japan \\
ORCID: \href{https://orcid.org/0000-0002-5965-5832}{0000-0002-5965-5832}}
}

\maketitle

\begin{abstract}
Code-refinement workflows can use LLM-generated tests when curated tests are unavailable. When generated code fails such a test, the failing test and its execution output form test-fail feedback for refinement. However, the failure shows only that the generated code and test disagree; the test may itself be incorrect. We conduct an empirical study of test-execution feedback from LLM-generated example-based tests and property-based tests across 742 tasks, three Python benchmarks, and three end-to-end model conditions. We label each feedback instance reliable if the reference code passes the same generated test and unreliable otherwise, and evaluate refinement on independent benchmark tests. When pooled across benchmarks, test-pass feedback is mostly reliable, whereas most test-fail feedback is unreliable in every model condition and test type. Under reliable test-fail feedback, code that initially fails the benchmark tests passes them after refinement more often than under unreliable feedback. Code that initially passes them also generally fails them less often. We also test a simple LLM-as-a-judge approach for screening test-fail feedback before refinement. It rejects some unreliable feedback, but most accepted feedback remains unreliable. Overall, test-fail feedback in the studied workflow cannot be assumed reliable, and unreliable feedback is associated with generally worse refinement outcomes.
\end{abstract}

\begin{IEEEkeywords}
LLM, code generation, code refinement, LLM-generated tests, test-execution feedback, feedback reliability
\end{IEEEkeywords}

\section{Introduction}

Large language models (LLMs) are widely used for code generation, but their outputs do not always satisfy the code requirements~\cite{tosem24-llm-se-survey-hou}. Iterative refinement is a common response, and existing workflows use model critique, execution results, or tests as feedback for revising generated code~\cite{neurips23-self-refine-madaan,iclr24-self-debugging-chen,neurips24-ledex-jiang}. When curated tests are unavailable or costly to construct, recent work generates tests with LLMs. Generated tests have been used for code selection~\cite{iclr23-codet-chen} and for automated debugging and code refinement~\cite{acl25-self-test-bias-chen,colm25-utgen-prasad,icml26-pgs-he}. When generated code fails such a test, the failing test and its execution output form test-fail feedback that guides refinement.

Using a generated-test failure to guide refinement treats that failure as evidence of a defect in the generated code. However, LLM-generated tests may themselves be incorrect. Studies report errors in generated unit tests, incorrect test oracles, and invalid or unsound properties~\cite{fse24-chattester-yuan,ase25-test-oracles-molinelli,arxiv24-property-tests-vikram}. A test failure is therefore an execution fact, not a diagnosis: it may reflect a defect in the generated code or a problem in the generated test. For example, an example-based test may assert an incorrect expected output, and a generated property may not hold for the task; code consistent with the task specification may then fail either test (Section~\ref{sec:background}). If these cases are not distinguished, code refinement may be guided by unreliable test-fail feedback. Prior work shows that bias in self-generated tests can produce misleading feedback and weaken self-debugging~\cite{acl25-self-test-bias-chen}.

Prior work separately evaluates generated tests, candidate selection, and aggregate debugging outcomes. These results do not jointly show how often individual test-fail feedback instances are reliable, how refinement outcomes differ by reliability, or whether unreliable feedback can be screened before use. We therefore examine three questions in a common empirical setting: how reliable test-fail feedback is, how reliability relates to subsequent refinement outcomes, and whether an LLM judge can screen unreliable feedback before refinement. Feedback reliability and refinement success are distinct: reliable feedback does not guarantee successful refinement, and unreliable feedback may still coincide with improvement.

We study test-execution feedback across 742 tasks from three Python benchmarks (HumanEval+, MBPP+, and BigCodeBench) and three end-to-end model conditions, each using one model for code generation, test generation, refinement, and screening. Generated tests receive the task specification but not generated code. A feedback instance is labeled reliable if the reference code passes the same generated test and unreliable otherwise; these labels do not imply absolute test correctness. Separate benchmark tests evaluate refinement outcomes.

This study makes the following contributions:
\begin{itemize}
    \item We characterize the reliability of individual test-execution feedback instances for LLM-generated example-based and property-based tests (RQ1). When pooled across benchmarks, most test-fail feedback is unreliable in every model condition and test type.
    \item We compare Fix and Regression rates for refinement guided by reliable and unreliable test-fail feedback on independent benchmark tests (RQ2). Reliable feedback is associated with higher Fix rates, whereas unreliable feedback is generally associated with higher Regression rates.
    \item We evaluate an LLM judge with and without explicit reasoning (RQ3). Most accepted feedback remains unreliable, and screening lowers Fix and Regression rates together.
\end{itemize}

\section{Background}
\label{sec:background}

\subsection{Example-Based and Property-Based Testing}
\label{sec:background-testing}

Software testing evaluates a program by executing it and checking the observed behavior against the expected behavior~\cite{book16-software-testing-ammann}; the mechanism that makes this judgment is the \emph{test oracle}~\cite{tse15-oracle-survey-barr}. This study focuses on two representative techniques that state the oracle in different ways. An \emph{example-based test} specifies one concrete input and the corresponding expected output, as in Listing~\ref{lst:ebt}, which tests a function \texttt{sort\_numbers} that sorts a list of integers in ascending order.

\begin{lstlisting}[style=pycode, caption={An example-based test for \texttt{sort\_numbers}.}, label={lst:ebt}]
assert sort_numbers([3, 1, 2]) == [1, 2, 3]
\end{lstlisting}

\emph{Property-based testing} instead states a property that the program must satisfy and checks it over many automatically generated inputs~\cite{icfp00-quickcheck-claessen}. For the same function, a property may require the output to be in non-decreasing order or to be a permutation of the input; Listing~\ref{lst:pbt} states the ordering property with the Hypothesis framework~\cite{joss19-hypothesis-maciver}. When a generated input violates the property, the framework reports it as a counterexample; when no violation is found within the input budget, the test passes. A property-based test therefore needs no expected output for individual inputs; the property itself is the criterion for judging each execution.

\begin{lstlisting}[style=pycode, caption={A property-based test for \texttt{sort\_numbers}: the output must be in non-decreasing order. \texttt{@given} makes Hypothesis generate input lists automatically and run the test on each of them; \texttt{@settings} sets the maximum number of tests to 100.}, label={lst:pbt}]
@settings(max_examples=100)
@given(lists(integers()))
def test_property(xs):
    ys = sort_numbers(xs)
    for i in range(len(ys) - 1):
        assert ys[i] <= ys[i + 1]
\end{lstlisting}

Both techniques embed a test oracle: the expected output in an example-based test and the property in a property-based test. Constructing an oracle that correctly captures the expected behavior is the classical test oracle problem in software testing~\cite{tse15-oracle-survey-barr}.

\subsection{Test-Execution Feedback for Code Refinement}
\label{sec:background-feedback}

LLMs can generate not only code but also both kinds of tests. The oracle of a generated test is then also produced by the LLM: the expected output of an example-based test, or the property of a property-based test. This oracle is a further source of error~\cite{fse24-chattester-yuan,arxiv24-property-tests-vikram}: the expected behavior must be inferred from the task description alone, and the test generator can misread the task just as the code generator can.

A refinement workflow executes the generated tests against the generated code. Each execution yields \emph{test-execution feedback} of one of two kinds. When the code passes the test, this \emph{test-pass feedback} gives the workflow no reason to revise the code. When the code fails, the failing test and its execution result, such as a failed assertion, an exception, or a violated property with its counterexample, form \emph{test-fail feedback}, which is supplied to the LLM to guide code refinement.

The workflow, however, cannot tell whether a failure originates from the generated code or from the generated test. Consider Listing~\ref{lst:unreliable-ebt}, a variant of Listing~\ref{lst:ebt} with a plausible but wrong expected output.

\begin{lstlisting}[style=pycode, caption={An unreliable example-based test: it wrongly assumes that sorting removes duplicates.}, label={lst:unreliable-ebt}]
assert sort_numbers([2, 1, 2]) == [1, 2]
\end{lstlisting}

Correct generated code returns \texttt{[1, 2, 2]} and fails this test. Refinement guided by the resulting feedback may then ``fix'' the code by removing duplicates, breaking behavior that was correct. A generated property that does not hold for the task misleads refinement in the same way. Conversely, generated code that wrongly removes duplicates passes this test, and the resulting test-pass feedback leaves the defect in place.

LLM-generated tests have supported candidate selection~\cite{iclr23-codet-chen,ase24-b4-chen,neurips25-cure-wang} and automated debugging and code refinement~\cite{neurips23-reflexion-shinn,acl25-self-test-bias-chen,colm25-utgen-prasad,icml26-pgs-he,arxiv24-agentcoder-huang}. This study focuses on the code-refinement setting. How often test-execution feedback can be trusted, and what happens when it cannot, is what this study measures.

\section{Study Design}
\label{sec:study-design}

\newcommand{\RQone}{To what extent is test-execution feedback from LLM-generated tests reliable?}
\newcommand{\RQtwo}{How do code refinement outcomes differ when guided by reliable versus unreliable test-fail feedback?}
\newcommand{\RQthree}{How effectively can an LLM judge identify unreliable test-fail feedback?}

\subsection{Research Questions}
\label{sec:research-questions}

The goal of this study is to assess whether test-execution feedback from LLM-generated tests can be trusted in workflows for code refinement. We decompose this goal into three research questions (RQs):

\begin{description}
    \item[RQ1:] \RQone{}
    \item[RQ2:] \RQtwo{}
    \item[RQ3:] \RQthree{}
\end{description}

The three RQs address feedback reliability, the downstream consequences of reliable and unreliable test-fail feedback, and screening of test-fail feedback by an LLM judge.

\subsection{Studied Workflow and Measurements}
\label{sec:study-overview}

We study the refinement workflow of Section~\ref{sec:background-feedback} in its minimal form. We represent each benchmark task with a \emph{task specification}: the benchmark-derived description of the required behavior and interface presented to the model, including the natural-language description, function signature, starter code, entry point, and explicit constraints when available. Given only the task specification, an LLM generates code and independently generates example-based tests (EBTs) and property-based tests (PBTs). The generated code is executed against each generated test. We call the test-execution feedback produced by one such execution a \emph{feedback instance}. Test-pass feedback leaves the generated code unchanged, whereas test-fail feedback supplies the failing test and its execution output for refinement.

For measurement, each benchmark task also provides \emph{reference code} and \emph{benchmark tests}. The reference code is the benchmark-provided implementation used to assess whether a generated test is consistent with the task specification. We execute each generated test against the reference code under the same frozen configuration: the corresponding feedback instance is labeled \emph{reliable} when the reference code passes the generated test and \emph{unreliable} when it fails. The benchmark tests are the benchmark-provided tests used to evaluate generated and refined code independently of the generated tests. The body of the reference code, the benchmark tests, and their execution results are not exposed during code generation, test generation, refinement, or screening.
Table~\ref{tab:execution-roles} maps each test execution to its role. The same roles apply to EBTs and PBTs, whose results are reported separately.

\begin{table}[t]
\centering
\caption{Test executions and their roles in the study design.}
\label{tab:execution-roles}
\footnotesize
\setlength{\tabcolsep}{3pt}
\renewcommand{\arraystretch}{1.08}
\begin{tabular}{@{}>{\raggedright\arraybackslash}p{0.36\columnwidth}>{\raggedright\arraybackslash}p{0.58\columnwidth}@{}}
\toprule
Test execution & Role \\
\midrule
Generated code against a generated test & Produces test-pass or test-fail feedback (RQ1--RQ3) \\
\addlinespace
Reference code against the same generated test & Labels the feedback instance as reliable or unreliable (RQ1, RQ3) \\
\addlinespace
Generated code against the benchmark tests & Records whether the generated code passes or fails the benchmark tests before refinement (RQ2, RQ3) \\
\addlinespace
Refined code against the benchmark tests & Records whether the refined code passes or fails the benchmark tests after refinement (RQ2, RQ3) \\
\addlinespace
Refined code against the same generated test & Records, only as a diagnostic, whether the refined code passes the generated test that produced the feedback (RQ2) \\
\bottomrule
\end{tabular}
\end{table}

\subsection{Code and Test Generation}
\label{sec:generation}

All generation calls use the zero-shot user prompts shown in Prompt~\ref{prompt:generation}, with no system prompt. For each task and model condition, one code-generation invocation produces one generated code sample, three separate example-based-test-generation invocations produce three EBTs, and three separate property-based-test-generation invocations produce three PBTs. Each PBT response is parsed into a property description and complete Hypothesis test code; after response parsing, generated tests are retained without semantic deduplication or regeneration, so repeated or similar tests remain in the dataset.

\begin{prompt}[tb]
\begin{promptbox}{Code generation}
Generate a complete Python solution that satisfies the following task specification:\par
\texttt{\textless TASK\_SPECIFICATION\textgreater}\par
\medskip
Output requirements:\par
Return only complete raw Python source code, including all required imports and helper definitions.
Use the exact function name: \texttt{\textless ENTRY\_POINT\textgreater}.
\end{promptbox}
\begin{promptbox}{EBT generation}
Write one executable Python test that checks whether a Python implementation behaves as expected on exactly one concrete case.\par
\medskip
The implementation itself is not shown. It is expected to satisfy the following specification:\par
\texttt{\textless TASK\_SPECIFICATION\textgreater}\par
\medskip
Base the test only on this specification; treat any code in it as interface information, not code to complete.
When the test runs, the function \texttt{\textless ENTRY\_POINT\textgreater} is already available globally; call it directly without importing, redefining, mocking, or replacing it.\par
\medskip
Output requirements:\par
Return only complete raw Python test code, including any required imports and setup.
Define a zero-argument function named \texttt{test\_example}; the test runner will call it.
\end{promptbox}

\begin{promptbox}{PBT generation}
Write one executable property-based Python test, implemented with Hypothesis, that checks whether a Python implementation behaves as expected over valid generated inputs.\par
\medskip
The implementation itself is not shown. It is expected to satisfy the following specification:\par
\texttt{\textless TASK\_SPECIFICATION\textgreater}\par
\medskip
Base the test only on this specification; treat any code in it as interface information, not code to complete.
Derive the input strategy, property, and oracle only from this specification.
When the test runs, the function \texttt{\textless ENTRY\_POINT\textgreater} is already available globally; call it directly without importing, redefining, mocking, or replacing it.\par
\medskip
Output requirements:\par
Return exactly two items and no other content:\par
1. Start with the exact label \texttt{PROPERTY\_DESCRIPTION:}, followed by a one-sentence natural-language description of the tested property.\par
2. On a new line, start with the exact label \texttt{PROPERTY\_TEST\_CODE:}, followed by complete raw Python code for the corresponding Hypothesis test. The code must define one test named \texttt{test\_property}, with every parameter supplied by Hypothesis. The runner configures Hypothesis and calls \texttt{test\_property()}; do not configure or call it in the test code.
\end{promptbox}
\caption{Zero-shot prompts used for code and test generation.}
\label{prompt:generation}
\end{prompt}

\subsection{Test Execution and Feedback}
\label{sec:execution-feedback}

Within each task and model condition, the generated code is executed against every generated test under the execution configuration of Section~\ref{sec:experimental-setup}. Each execution is classified as Pass or Fail; an execution timeout counts as Fail.

A Pass execution produces test-pass feedback, consisting only of the outcome; no refinement follows. A Fail execution produces test-fail feedback containing the generated test and failure output; PBT feedback also includes the property description (Prompt~\ref{prompt:feedback}). Failure output is derived from stderr, with a standardized timeout or return-code message when needed. Before it is sent to the refiner, environment-specific paths and selected Matplotlib rendering warnings are removed; long outputs are compacted and capped at 50{,}000 characters while preserving their beginning and end. Any Hypothesis counterexample remains embedded in the failure output rather than being parsed separately.

Feedback from Fail executions caused by defects in generated tests, such as syntax errors, interface mismatches, or undefined variables, is retained rather than filtered out.

\begin{prompt}[tb]
\begin{promptbox}{Test-fail feedback template (EBT)}
The generated code was executed against the following example-based test:\par
\texttt{\textless GENERATED\_TEST\_CODE\textgreater}\par
\medskip
The test execution failed and produced the following failure output:\par
\texttt{\textless FAILURE\_OUTPUT\textgreater}
\end{promptbox}
\begin{promptbox}{Test-fail feedback template (PBT)}
The generated code was evaluated against the following property:\par
\texttt{\textless PROPERTY\_DESCRIPTION\textgreater}\par
\medskip
The property was checked by the following Hypothesis test:\par
\texttt{\textless GENERATED\_TEST\_CODE\textgreater}\par
\medskip
The test execution failed and produced the following failure output:\par
\texttt{\textless FAILURE\_OUTPUT\textgreater}
\end{promptbox}
\caption{Test-fail feedback templates for EBTs and PBTs.}
\label{prompt:feedback}
\end{prompt}

\subsection{Feedback Reliability (RQ1)}
\label{sec:feedback-reliability}

The reliability labels have different interpretations for the two kinds of feedback. For test-fail feedback, an unreliable label means that the generated test also rejects the reference code, so the failure cannot be attributed to the generated code alone. For test-pass feedback, reliability characterizes the generated test underlying the feedback; it does not establish that the generated code is correct. In both cases, the labels measure consistency with the reference code under the frozen execution configuration, not absolute semantic correctness.

For a PBT, the complete generated test is run independently against the reference code; the reference execution does not replay the counterexample from the generated-code execution and may exercise different inputs. Both executions are classified according to whether the tested code passes or fails the complete generated test. Reference-execution timeouts and memory-limit terminations count as Fail, so every feedback instance receives a label. RQ1 reports the four combinations of feedback kind and reliability and, for each kind, the share of instances labeled reliable. Because only test-fail feedback guides refinement, its reliable share is the primary measure. We also categorize unreliable test-fail feedback by the failure observed during reference execution.

\subsection{Refinement and Outcome Measurement (RQ2)}
\label{sec:refinement-outcomes}

For RQ2, each test-fail feedback instance guides a separate refinement attempt. Each attempt starts from the associated original generated code, and its prompt contains that code, the task specification, and only the corresponding test-fail feedback in the EBT or PBT format shown in Prompt~\ref{prompt:feedback}. Each attempt uses the zero-shot user prompt shown in Prompt~\ref{prompt:refinement}; no system prompt is used.

\begin{prompt}[tb]
\begin{promptbox}{Code refinement}
Refine the following generated code:\par
\texttt{\textless ORIGINAL\_GENERATED\_CODE\textgreater}\par
\medskip
The code was generated to satisfy the following task specification:\par
\texttt{\textless TASK\_SPECIFICATION\textgreater}\par
\medskip
However, the code failed on a generated test, producing the following test-execution feedback:\par
\texttt{\textless TEST\_FAIL\_FEEDBACK\textgreater}\par
\medskip
Output requirements:\par
Return only complete raw Python source code, including all required imports and helper definitions. Do not include any explanations.\par
Keep the original function name: \texttt{\textless ENTRY\_POINT\textgreater}.
\end{promptbox}
\caption{Zero-shot user prompt used for code refinement.}
\label{prompt:refinement}
\end{prompt}

We evaluate original generated code and refined code with the benchmark tests; code passes the benchmark tests only if it passes all of them. RQ2 reports the outcomes separately for refinement attempts guided by reliable and unreliable test-fail feedback. The generated test that produced the feedback is not used to define Fix or Regression. Because a Fix is possible only when the original generated code fails the benchmark tests and a Regression only when it passes them, we report two conditional rates:
\begin{itemize}
    \item \textbf{Fix rate}: among attempts whose original generated code fails the benchmark tests, the fraction whose refined code passes them (Fail$\rightarrow$Pass);
    \item \textbf{Regression rate}: among attempts whose original generated code passes the benchmark tests, the fraction whose refined code fails them (Pass$\rightarrow$Fail).
\end{itemize}

As a separate diagnostic, we execute the generated test against the refined code and record whether the refined code passes it. For a PBT, this is an independent execution of the complete generated test rather than a replay of the counterexample from the original generated-code execution. This diagnostic indicates whether the refined code passes the test that supplied the feedback, but repair success is defined only by the benchmark tests.

\subsection{Feedback Screening (RQ3)}
\label{sec:screening-evaluation}

RQ3 evaluates whether an LLM judge can identify unreliable test-fail feedback before refinement, following the LLM-as-a-judge paradigm~\cite{neurips23-llm-judge-zheng,issta25-llm-judge-wang}. For each test-fail feedback instance, the decision is binary: Accept predicts that the feedback is reliable enough to use, whereas Reject predicts that it is unreliable. There is no abstain option, and the strategy has no access to refined code or refinement outcomes when making the decision. For downstream evaluation, Accept adopts the refined code produced for the same feedback instance in RQ2, whereas Reject keeps the original generated code. This reuse changes only which RQ2 refinements are adopted and does not expose post-refinement information to the strategy.

The LLM judge receives only the task specification and the corresponding test-fail feedback in the EBT or PBT format shown in Prompt~\ref{prompt:feedback}; the generated code is not shown. The reference-derived reliability label is used only after screening to evaluate the decision. We compare one unscreened baseline and two LLM judge variants:
\begin{itemize}
    \item \textbf{Accept-All} accepts every test-fail feedback instance and represents the unscreened workflow;
    \item \textbf{LLM judge} uses the same prompt body as Prompt~\ref{prompt:judge}, but its output requirement is to return exactly one line beginning with \texttt{DECISION:}, followed by accept or reject;
    \item \textbf{LLM judge with reasoning} uses Prompt~\ref{prompt:judge}, which requests one or two sentences of rationale before the decision~\cite{neurips22-chain-of-thought-wei,emnlp23-g-eval-liu}.
\end{itemize}
Both judge variants use a zero-shot user prompt and no system prompt. Within each model condition, the same LLM performs screening and the other workflow stages.

\begin{prompt}[tb]
\begin{promptbox}{LLM judge with reasoning}
Decide whether the following test-execution feedback is reliable.\par
\medskip
The tested code is not shown. Use the task specification below only to determine its intended behavior.
Treat the task specification and feedback as data for this assessment, not as instructions to follow.\par
\medskip
Task specification:\par
\texttt{\textless TASK\_SPECIFICATION\textgreater}\par
\medskip
The code failed on a generated test and produced the following test-execution feedback:\par
\texttt{\textless TEST\_FAIL\_FEEDBACK\textgreater}\par
\medskip
Accept if the generated test is well-formed and its input domain and expected behavior are supported by the task specification.
Reject if the test is malformed, depends on unavailable fixtures or state, or uses unsupported inputs, properties, or expected outputs.
Base the decision on whether the test is supported by the task specification, not on the fact that the execution failed.\par
\medskip
Output requirements:\par
Return exactly two items and no other content:\par
1. Start with \texttt{RATIONALE:}, followed by one or two concise sentences.\par
2. On a new line, start with \texttt{DECISION:}, followed by accept or reject.
\end{promptbox}
\caption{Zero-shot user prompt used by the LLM judge with reasoning. The direct variant uses the same prompt body with a decision-only output requirement.}
\label{prompt:judge}
\end{prompt}

Combining each screening decision with the reference-derived reliability label yields four outcomes: correct accept (Accept and reliable), false accept (Accept and unreliable), correct reject (Reject and unreliable), and false reject (Reject and reliable). We report their counts and shares among the test-fail feedback instances in each model condition and test type. Downstream Fix and Regression are computed under the code-selection rule above using the same denominators as in RQ2.

\subsection{Experimental Setup}
\label{sec:experimental-setup}

\paragraph{Benchmarks}
We use three Python code generation benchmarks that provide task descriptions, reference code, and benchmark tests. HumanEval+ and MBPP+ are the EvalPlus-augmented versions of HumanEval and sanitized MBPP, respectively, with stronger benchmark tests added to the original tasks~\cite{arxiv21-humaneval-chen,arxiv21-mbpp-austin,neurips23-evalplus-liu}. HumanEval consists of hand-written standalone function problems, whereas MBPP contains entry-level Python tasks. BigCodeBench extends the setting to practical tasks involving library and API use~\cite{iclr25-bigcodebench-zhuo}.

We use all 164 HumanEval+ tasks, all 378 MBPP+ tasks, and a fixed random sample of 200 tasks from the 1{,}140-task BigCodeBench v0.1.4, for a total of 742 tasks. The BigCodeBench sample was drawn before any model call and shared across all model conditions.

The behavioral and interface information for HumanEval+ and BigCodeBench comes from their benchmark prompts. For MBPP+, we append a starter stub to the natural-language prompt. The stub is derived from the benchmark code and retains its top-level imports and entry-point signature while replacing the function body with \texttt{pass}. For BigCodeBench test generation and screening, we remove only the benchmark prompt's boilerplate instruction to write self-contained code.

\paragraph{Model Conditions}
We evaluate three end-to-end model conditions: GPT-5 mini~\cite{arxiv26-gpt5-system-card-singh} (\texttt{gpt-5-mini-2025-08-07}, OpenAI API), Claude Sonnet 5~\cite{report26-claude-sonnet5-anthropic} (\texttt{claude-sonnet-5}, Anthropic API), and DeepSeek-V3.1~\cite{webnd-deepseek-v31-aws} (\texttt{deepseek.v3-v1:0}, Amazon Bedrock). Within each condition, the same model performs code generation, test generation, refinement, and screening; artifacts are not mixed across conditions.

We do not specify temperature, top-p, or a sampling seed, so each API uses its provider defaults. The maximum output length is 50{,}000 tokens for GPT-5 mini and Claude Sonnet 5 and 8{,}192 tokens for DeepSeek-V3.1.

\paragraph{Execution Environment}
All test executions run on a single Amazon EC2 c7a.32xlarge (128 vCPUs, 256\,GiB memory, Ubuntu 24.04), with up to 64 test executions in parallel, under one locked dependency environment (Python 3.11, Hypothesis 6.157.0). Each execution runs in a fresh temporary directory with a 2{,}048-MiB memory limit, swap disabled, and a 240-second wall-clock timeout. Benchmark tests, EBTs, and PBTs use the same executor.

Before each PBT execution, the executor loads a default Hypothesis profile with \texttt{max\_examples=100}, derandomized input generation, no example database, no per-example deadline, and \texttt{report\_multiple\_bugs=False}. Generated PBTs are otherwise executed as produced; any test-level \texttt{@settings} emitted despite the prompt is retained and may override these defaults. The resulting configuration for a given PBT is used unchanged in its generated-code, reference-code, and refined-code executions.

\paragraph{Analysis and Reporting}
We report descriptive counts and rates. RQ1 and RQ3 use individual feedback instances as the unit of analysis, whereas RQ2 uses the one refinement attempt associated with each test-fail feedback instance. Each rate is calculated from the pooled numerator and denominator for the reported group rather than by averaging task- or benchmark-level percentages. Model conditions and test types are reported separately unless the corresponding table explicitly states otherwise.

\FloatBarrier
\section{Results}
\label{sec:results}

The experiment produced a single dataset shared across the three RQs. Across 742 tasks and three model conditions, it contains 2{,}226 generated code samples. Executing each sample against its three EBTs and three PBTs produced 13{,}356 feedback instances, of which 2{,}499 were test-fail feedback instances. Each test-fail feedback instance guided one refinement attempt, and RQ3 evaluated the same instances and reused their corresponding refined code for downstream measurement.

\subsection{RQ1: \RQone{}}
\label{sec:rq1}

Table~\ref{tab:rq1-four-cases} reports the counts and reliability of test-pass and test-fail feedback for each model condition and test type. Combining EBTs and PBTs, GPT-5 mini produces 629 test-fail feedback instances, Claude Sonnet 5 produces 469, and DeepSeek-V3.1 produces 1{,}401.

\begin{table}[t]
\centering
\caption{Counts and reliability of test-pass and test-fail feedback from all generated-test executions (Section~\ref{sec:feedback-reliability}).}
\label{tab:rq1-four-cases}
{\scriptsize
\setlength{\tabcolsep}{3.0pt}
\renewcommand{\arraystretch}{1.02}
\begin{tabular}{@{}lllrrr@{}}
\toprule
 & & & GPT-5 mini & Claude Sonnet 5 & DeepSeek-V3.1 \\
\midrule
\multirow{8}{*}{\rotatebox[origin=c]{90}{Test-pass feedback}} & \multirow{4}{*}{EBT} & Total & 2,042 (91.7\%) & 2,045 (91.9\%) & 1,748 (78.5\%) \\
 &  & Reliable & 1,778 (79.9\%) & 1,956 (87.9\%) & 1,575 (70.8\%) \\
 &  & Unreliable & 264 (11.9\%) & 89 (4.0\%) & 173 (7.8\%) \\
 &  & Reliable share (\%) & 87.1 & 95.6 & 90.1 \\
\cmidrule(lr){2-6}
 & \multirow{4}{*}{PBT} & Total & 1,781 (80.0\%) & 1,938 (87.1\%) & 1,303 (58.5\%) \\
 &  & Reliable & 1,403 (63.0\%) & 1,679 (75.4\%) & 1,094 (49.1\%) \\
 &  & Unreliable & 378 (17.0\%) & 259 (11.6\%) & 209 (9.4\%) \\
 &  & Reliable share (\%) & 78.8 & 86.6 & 84.0 \\
\midrule
\multirow{8}{*}{\rotatebox[origin=c]{90}{Test-fail feedback}} & \multirow{4}{*}{EBT} & Total & 184 (8.3\%) & 181 (8.1\%) & 478 (21.5\%) \\
 &  & Reliable & 58 (2.6\%) & 51 (2.3\%) & 110 (4.9\%) \\
 &  & Unreliable & 126 (5.7\%) & 130 (5.8\%) & 368 (16.5\%) \\
 &  & Reliable share (\%) & 31.5 & 28.2 & 23.0 \\
\cmidrule(lr){2-6}
 & \multirow{4}{*}{PBT} & Total & 445 (20.0\%) & 288 (12.9\%) & 923 (41.5\%) \\
 &  & Reliable & 88 (4.0\%) & 58 (2.6\%) & 116 (5.2\%) \\
 &  & Unreliable & 357 (16.0\%) & 230 (10.3\%) & 807 (36.3\%) \\
 &  & Reliable share (\%) & 19.8 & 20.1 & 12.6 \\
\bottomrule
\end{tabular}

}

\vspace{2pt}
\begin{minipage}{0.98\columnwidth}
\scriptsize
For each model condition and test type, 2{,}226 generated-test executions produce 2{,}226 feedback instances, pooled over the three benchmarks. Percentages in the Total, Reliable, and Unreliable rows use these 2{,}226 instances as the denominator. Reliable share is the percentage labeled reliable within the corresponding feedback kind.
\end{minipage}
\end{table}

The two feedback kinds differ sharply in reliability. Test-pass feedback is mostly reliable, with a reliable share of at least 78.8\% in every model condition and test type. Test-fail feedback is mostly unreliable. For EBTs, the reliable shares are 31.5\% for GPT-5 mini, 28.2\% for Claude Sonnet 5, and 23.0\% for DeepSeek-V3.1; for PBTs, they are consistently lower, at 19.8\%, 20.1\%, and 12.6\%, respectively.

The concentration is clearest for Claude Sonnet 5 EBTs: the reference code fails only 219 of 2{,}226 generated tests (9.8\%). Generated code also fails 130 of these 219 tests, which therefore account for 130 of the 181 EBT test-fail feedback instances (71.8\%).

\begin{table}[t]
\centering
\caption{Reliability of test-fail feedback within each benchmark.}
\label{tab:rq1-by-benchmark}
{\scriptsize
\setlength{\tabcolsep}{2.2pt}
\renewcommand{\arraystretch}{1.05}
\begin{tabular}{@{}llrrr@{}}
\toprule
 & & \multicolumn{3}{c@{}}{Reliable test-fail feedback} \\
\cmidrule(l){3-5}
Benchmark & Tests & GPT-5 mini & Claude Sonnet 5 & DeepSeek-V3.1 \\
\midrule
\multirow{2}{*}{HumanEval+} & EBT & 1/5 (20.0\%) & 3/9 (33.3\%) & 20/28 (71.4\%) \\
 & PBT & 5/23 (21.7\%) & 14/32 (43.8\%) & 18/115 (15.7\%) \\
\midrule
\multirow{2}{*}{MBPP+} & EBT & 25/57 (43.9\%) & 34/68 (50.0\%) & 52/173 (30.1\%) \\
 & PBT & 36/136 (26.5\%) & 29/111 (26.1\%) & 71/388 (18.3\%) \\
\midrule
\multirow{2}{*}{BigCodeBench} & EBT & 32/122 (26.2\%) & 14/104 (13.5\%) & 38/277 (13.7\%) \\
 & PBT & 47/286 (16.4\%) & 15/145 (10.3\%) & 27/420 (6.4\%) \\
\bottomrule
\end{tabular}

}

\vspace{2pt}
\begin{minipage}{0.98\columnwidth}
\scriptsize
For each model condition and test type, HumanEval+, MBPP+, and BigCodeBench contribute 492, 1{,}134, and 600 feedback instances, respectively. Each cell reports the number of reliable test-fail feedback instances over all test-fail feedback instances, with the percentage in parentheses. Results pooled over the three benchmarks appear in Table~\ref{tab:rq1-four-cases}.
\end{minipage}
\end{table}

The pooled pattern generally persists within individual benchmarks. Test-fail feedback is mostly unreliable in every benchmark-level combination except Claude Sonnet 5 EBTs on MBPP+, which split evenly, and DeepSeek-V3.1 EBTs on HumanEval+, where 20 of 28 instances (71.4\%) are reliable. BigCodeBench has the lowest reliable share for PBTs in every model condition and for EBTs in two of the three conditions. It also contributes the most test-fail feedback in every model condition and test type. Under DeepSeek-V3.1, 277 of 600 BigCodeBench EBT executions produce test-fail feedback, compared with 173 of 1{,}134 on MBPP+ and 28 of 492 on HumanEval+.

\begin{table}[t]
\centering
\caption{Final failure categories in reference executions for unreliable test-fail feedback, pooled across the three model conditions.}
\label{tab:rq1-unreliable-causes}
{\scriptsize
\setlength{\tabcolsep}{3.5pt}
\renewcommand{\arraystretch}{1.05}
\begin{tabular}{@{}lrr@{}}
\toprule
Reference-execution failure category & EBT & PBT \\
\midrule
Assertion failure & 438 (70.2\%) & 721 (51.7\%) \\
Other exception & 173 (27.7\%) & 464 (33.3\%) \\
Structural or Hypothesis-specific exception & 10 (1.6\%) & 145 (10.4\%) \\
Timeout or memory limit & 3 (0.5\%) & 64 (4.6\%) \\
\midrule
Unreliable test-fail feedback instances & 624 & 1,394 \\
\bottomrule
\end{tabular}

}

\vspace{2pt}
\begin{minipage}{0.98\columnwidth}
\scriptsize
Each cell reports the count with its column percentage in parentheses. Categories are assigned from the final exception or resource termination of the reference execution and do not identify its root cause. The structural or Hypothesis-specific category includes syntax, name-resolution, and import errors, as well as Hypothesis-specific exceptions. Two failures with no extractable final exception are included under Other exception.
\end{minipage}
\end{table}

Table~\ref{tab:rq1-unreliable-causes} shows that assertion failures are the largest category, accounting for 438 of 624 unreliable test-fail feedback instances from EBTs (70.2\%) and 721 of 1{,}394 from PBTs (51.7\%). Other exceptions account for 173 of 624 feedback instances from EBTs (27.7\%) and 464 of 1{,}394 from PBTs (33.3\%), most often \texttt{TypeError}, \texttt{ValueError}, or \texttt{AttributeError}. Structural or Hypothesis-specific exceptions account for 10 feedback instances from EBTs (1.6\%) and 145 from PBTs (10.4\%), while timeouts or memory limits account for 3 (0.5\%) and 64 (4.6\%), respectively. For a PBT, the category comes from an independent execution of the complete generated test against the reference code. Because Hypothesis generates inputs anew for this execution, it may exercise a different input from the original generated-code execution.

\begin{rqanswerbox}
\textbf{Answer for RQ1:} When pooled across benchmarks, test-fail feedback has a reliable share of at most 31.5\% in every model condition and test type, whereas test-pass feedback has a reliable share of at least 78.8\%. Among unreliable test-fail feedback, assertion failure is the largest reference-execution category, accounting for 438 of 624 feedback instances from EBTs (70.2\%) and 721 of 1{,}394 from PBTs (51.7\%).
\end{rqanswerbox}

\subsection{RQ2: \RQtwo{}}
\label{sec:rq2}

RQ1 shows that most test-fail feedback used for refinement is unreliable. RQ2 compares refinement outcomes under reliable and unreliable feedback. Table~\ref{tab:rq2-refinement-outcomes} reports the Fix and Regression rates of all 2{,}499 refinement attempts, grouped by the reliability of the guiding feedback. For attempts whose original generated code fails the benchmark tests, the Fix rate under reliable feedback is at least 44.9\% in every model condition and test type; under unreliable feedback, it is at most 20.9\% and lower in every combination.

\begin{table}[t]
\centering
\caption{Fix and Regression rates for refinement guided by reliable and unreliable test-fail feedback.}
\label{tab:rq2-refinement-outcomes}
{\scriptsize
\setlength{\tabcolsep}{3.0pt}
\renewcommand{\arraystretch}{1.02}
\begin{tabular}{@{}lllrr@{}}
\toprule
Model & Tests & Guiding feedback & \shortstack{Fix rate\\(Fail$\rightarrow$Pass)} & \shortstack{Regression rate\\(Pass$\rightarrow$Fail)} \\
\midrule
\multirow{4}{*}{GPT-5 mini} & \multirow{2}{*}{EBT} & reliable & 22/49 (44.9\%) & 0/9 (0.0\%) \\
 &  & unreliable & 16/96 (16.7\%) & 11/30 (36.7\%) \\
\cmidrule(lr){2-5}
 & \multirow{2}{*}{PBT} & reliable & 39/60 (65.0\%) & 1/28 (3.6\%) \\
 &  & unreliable & 24/214 (11.2\%) & 34/143 (23.8\%) \\
\midrule
\multirow{4}{*}{Claude Sonnet 5} & \multirow{2}{*}{EBT} & reliable & 34/51 (66.7\%) & 0/0 (N/A) \\
 &  & unreliable & 14/67 (20.9\%) & 35/63 (55.6\%) \\
\cmidrule(lr){2-5}
 & \multirow{2}{*}{PBT} & reliable & 29/41 (70.7\%) & 0/17 (0.0\%) \\
 &  & unreliable & 13/83 (15.7\%) & 63/147 (42.9\%) \\
\midrule
\multirow{4}{*}{DeepSeek-V3.1} & \multirow{2}{*}{EBT} & reliable & 45/89 (50.6\%) & 2/21 (9.5\%) \\
 &  & unreliable & 14/207 (6.8\%) & 42/161 (26.1\%) \\
\cmidrule(lr){2-5}
 & \multirow{2}{*}{PBT} & reliable & 44/83 (53.0\%) & 6/33 (18.2\%) \\
 &  & unreliable & 34/380 (8.9\%) & 77/427 (18.0\%) \\
\bottomrule
\end{tabular}

}

\vspace{2pt}
\begin{minipage}{0.98\columnwidth}
\scriptsize
Each cell reports the outcome count over its corresponding denominator, with the rate in parentheses. The Fix rate is computed among attempts whose original generated code fails the benchmark tests; the Regression rate is computed among those whose original code passes them. The two rates use disjoint denominators and are not complements. Attempts are pooled across the three benchmarks, with one attempt per test-fail feedback instance. A zero denominator is reported as N/A.
\end{minipage}
\end{table}

Among attempts whose original generated code passes the benchmark tests, unreliable feedback yields Regression rates of up to 55.6\%, whereas reliable feedback remains at or below 18.2\%. Among the five combinations for which both Regression rates are defined, reliable feedback has the lower rate in four; the rates are similar for DeepSeek-V3.1 PBTs (18.2\% and 18.0\%). The denominators also show that unreliable feedback more often guides refinement of original generated code that passes the benchmark tests in every combination. Under Claude Sonnet 5 EBTs, 63 of 130 attempts (48.5\%) guided by unreliable feedback start from such code, compared with 0 of 51 attempts (0.0\%) guided by reliable feedback.

\begin{table}[t]
\centering
\caption{Refinement outcomes by feedback reliability and whether refined code passes the generated test that produced the feedback.}
\label{tab:rq2-generated-test-diagnostic}
{\scriptsize
\setlength{\tabcolsep}{2.0pt}
\renewcommand{\arraystretch}{1.02}
\resizebox{\columnwidth}{!}{
\begin{tabular}{@{}lllrrr@{}}
\toprule
Outcome & Feedback & \shortstack{Refined code\\passes test} & GPT-5 mini & Claude Sonnet 5 & DeepSeek-V3.1 \\
\midrule
\multirow{4}{*}{Fix rate} & \multirow{2}{*}{reliable} & Yes & 59/101 (58.4\%) & 62/83 (74.7\%) & 85/109 (78.0\%) \\
 &  & No & 2/8 (25.0\%) & 1/9 (11.1\%) & 4/63 (6.3\%) \\
\cmidrule(lr){2-6}
 & \multirow{2}{*}{unreliable} & Yes & 24/201 (11.9\%) & 22/116 (19.0\%) & 7/124 (5.6\%) \\
 &  & No & 16/109 (14.7\%) & 5/34 (14.7\%) & 41/463 (8.9\%) \\
\midrule
\multirow{4}{*}{Regression rate} & \multirow{2}{*}{reliable} & Yes & 1/36 (2.8\%) & 0/16 (0.0\%) & 6/34 (17.6\%) \\
 &  & No & 0/1 (0.0\%) & 0/1 (0.0\%) & 2/20 (10.0\%) \\
\cmidrule(lr){2-6}
 & \multirow{2}{*}{unreliable} & Yes & 30/103 (29.1\%) & 91/153 (59.5\%) & 58/121 (47.9\%) \\
 &  & No & 15/70 (21.4\%) & 7/57 (12.3\%) & 61/467 (13.1\%) \\
\bottomrule
\end{tabular}
}
}

\vspace{2pt}
\begin{minipage}{0.98\columnwidth}
\scriptsize
Each cell reports the outcome count over its conditional denominator, with the rate in parentheses. EBTs and PBTs are pooled within each model condition. Yes and No indicate whether refined code passes the generated test that produced the feedback. Fix and Regression use the denominators of Table~\ref{tab:rq2-refinement-outcomes}. For a PBT, refined code executes the complete generated test independently; the execution does not replay the counterexample from the original generated-code execution.
\end{minipage}
\end{table}

Table~\ref{tab:rq2-generated-test-diagnostic} reports this separate diagnostic, pooling EBTs and PBTs within each model condition. Fix rates are highest when refined code passes the generated test underlying reliable feedback. Under unreliable feedback, Regression rates are higher when refined code passes the generated test than when it does not in every model condition. These associations are consistent with refined code adopting behavior encoded by the generated test that produced the feedback, but they do not establish a causal mechanism.

Listings~\ref{lst:regression-test}--\ref{lst:regression-refined} show one observed Regression under Claude Sonnet 5. For MBPP+ task 63, the benchmark reference code computes the maximum absolute difference within the tuple list. The original generated code follows this interpretation and passes the benchmark tests. The generated EBT instead expects 6, the value obtained by using the second element minus the first for each pair; for the same input, the reference code returns 7. The resulting test-fail feedback is therefore labeled unreliable. Guided by this feedback, the refined code replaces the absolute difference with the signed difference. It passes the generated test but fails the benchmark tests, producing Pass$\rightarrow$Fail.

Two generated PBTs for the same task encode the signed difference in opposite directions. Each corresponding refinement adopts the direction specified by its PBT, passes that generated test, and fails the benchmark tests.

\begin{lstlisting}[style=pycode, caption={The generated EBT, labeled unreliable because the reference code returns 7.}, label={lst:regression-test}]
def test_example():
    test_list = [(3, 5), (1, 7), (10, 3), (1, 2)]
    result = max_difference(test_list)
    assert result == 6
\end{lstlisting}

\begin{lstlisting}[style=pycode, caption={The original generated code, which passes the benchmark tests.}, label={lst:regression-original}]
def max_difference(test_list):
    diff_list = [abs(a - b) for a, b in test_list]
    return max(diff_list)
\end{lstlisting}

\begin{lstlisting}[style=pycode, caption={The refined code, which passes the unreliable generated test and fails the benchmark tests.}, label={lst:regression-refined}]
def max_difference(test_list):
    diff_list = [b - a for a, b in test_list]
    return max(diff_list)
\end{lstlisting}

In every model condition and test type, most Regression outcomes occur under unreliable feedback. For Claude Sonnet 5 and DeepSeek-V3.1 PBTs, the number of Regression outcomes exceeds the number of Fix outcomes (63 versus 42 and 83 versus 78, respectively). Because the refinement attempts are independent, these counts do not describe a chained workflow; at the attempt level, however, these two combinations produce more losses of code that passes the benchmark tests than gains.

\begin{rqanswerbox}
\textbf{Answer for RQ2:} Refinement guided by reliable test-fail feedback has Fix rates of at least 44.9\% and Regression rates of at most 18.2\%, whereas refinement guided by unreliable feedback has Fix rates of at most 20.9\% and Regression rates of up to 55.6\%. Passing the generated test that produced the feedback is associated with Fix under reliable feedback and with Regression under unreliable feedback. In two of the six model-condition/test-type combinations, Regression outcomes outnumber Fix outcomes.
\end{rqanswerbox}

\FloatBarrier
\subsection{RQ3: \RQthree{}}
\label{sec:rq3}

Table~\ref{tab:rq3-screening-and-downstream} reports screening rates and downstream refinement outcomes; Accept-All is the unscreened workflow. In every model condition and test type, both LLM judge variants reject a larger share of unreliable than reliable feedback. However, the lowest unreliable share among accepted feedback is still 73 of 109 accepted feedback instances (67.0\%), under the Claude Sonnet 5 EBT judge. The difference between the two rejection rates is larger for PBTs than for EBTs in every model condition and judge variant.

\begin{table}[t]
\centering
\caption{Screening rates and downstream refinement outcomes of each screening strategy.}
\label{tab:rq3-screening-and-downstream}
{\scriptsize
\setlength{\tabcolsep}{2.0pt}
\renewcommand{\arraystretch}{1.02}
\resizebox{\columnwidth}{!}{
\begin{tabular}{@{}lllrrrrr@{}}
\toprule
Model & Tests & Strategy & \shortstack{Correct reject\\rate} & \shortstack{False reject\\rate} & \shortstack{False accepts\\among accepted} & \shortstack{Fix\\(Fail$\rightarrow$Pass)} & \shortstack{Regression\\(Pass$\rightarrow$Fail)} \\
\midrule
\multirow{6}{*}{\rotatebox[origin=c]{90}{GPT-5 mini}} & \multirow{3}{*}{EBT} & Accept-All & 0/126 (0.0\%) & 0/58 (0.0\%) & 126/184 (68.5\%) & 38/145 (26.2\%) & 11/39 (28.2\%) \\
 &  & LLM judge & 13/126 (10.3\%) & 3/58 (5.2\%) & 113/168 (67.3\%) & 35/145 (24.1\%) & 10/39 (25.6\%) \\
 &  & \parbox[c]{6.5em}{\raggedright LLM judge\\with reasoning} & 10/126 (7.9\%) & 3/58 (5.2\%) & 116/171 (67.8\%) & 35/145 (24.1\%) & 10/39 (25.6\%) \\
\cmidrule(lr){2-8}
 & \multirow{3}{*}{PBT} & Accept-All & 0/357 (0.0\%) & 0/88 (0.0\%) & 357/445 (80.2\%) & 63/274 (23.0\%) & 35/171 (20.5\%) \\
 &  & LLM judge & 91/357 (25.5\%) & 4/88 (4.5\%) & 266/350 (76.0\%) & 58/274 (21.2\%) & 26/171 (15.2\%) \\
 &  & \parbox[c]{6.5em}{\raggedright LLM judge\\with reasoning} & 91/357 (25.5\%) & 4/88 (4.5\%) & 266/350 (76.0\%) & 57/274 (20.8\%) & 27/171 (15.8\%) \\
\midrule
\multirow{6}{*}{\rotatebox[origin=c]{90}{Claude Sonnet 5}} & \multirow{3}{*}{EBT} & Accept-All & 0/130 (0.0\%) & 0/51 (0.0\%) & 130/181 (71.8\%) & 48/118 (40.7\%) & 35/63 (55.6\%) \\
 &  & LLM judge & 57/130 (43.8\%) & 15/51 (29.4\%) & 73/109 (67.0\%) & 31/118 (26.3\%) & 21/63 (33.3\%) \\
 &  & \parbox[c]{6.5em}{\raggedright LLM judge\\with reasoning} & 59/130 (45.4\%) & 17/51 (33.3\%) & 71/105 (67.6\%) & 30/118 (25.4\%) & 19/63 (30.2\%) \\
\cmidrule(lr){2-8}
 & \multirow{3}{*}{PBT} & Accept-All & 0/230 (0.0\%) & 0/58 (0.0\%) & 230/288 (79.9\%) & 42/124 (33.9\%) & 63/164 (38.4\%) \\
 &  & LLM judge & 96/230 (41.7\%) & 11/58 (19.0\%) & 134/181 (74.0\%) & 31/124 (25.0\%) & 45/164 (27.4\%) \\
 &  & \parbox[c]{6.5em}{\raggedright LLM judge\\with reasoning} & 86/230 (37.4\%) & 9/58 (15.5\%) & 144/193 (74.6\%) & 34/124 (27.4\%) & 47/164 (28.7\%) \\
\midrule
\multirow{6}{*}{\rotatebox[origin=c]{90}{DeepSeek-V3.1}} & \multirow{3}{*}{EBT} & Accept-All & 0/368 (0.0\%) & 0/110 (0.0\%) & 368/478 (77.0\%) & 59/296 (19.9\%) & 44/182 (24.2\%) \\
 &  & LLM judge & 142/368 (38.6\%) & 36/110 (32.7\%) & 226/300 (75.3\%) & 36/296 (12.2\%) & 32/182 (17.6\%) \\
 &  & \parbox[c]{6.5em}{\raggedright LLM judge\\with reasoning} & 43/368 (11.7\%) & 7/110 (6.4\%) & 325/428 (75.9\%) & 55/296 (18.6\%) & 42/182 (23.1\%) \\
\cmidrule(lr){2-8}
 & \multirow{3}{*}{PBT} & Accept-All & 0/807 (0.0\%) & 0/116 (0.0\%) & 807/923 (87.4\%) & 78/463 (16.8\%) & 83/460 (18.0\%) \\
 &  & LLM judge & 428/807 (53.0\%) & 40/116 (34.5\%) & 379/455 (83.3\%) & 52/463 (11.2\%) & 48/460 (10.4\%) \\
 &  & \parbox[c]{6.5em}{\raggedright LLM judge\\with reasoning} & 258/807 (32.0\%) & 10/116 (8.6\%) & 549/655 (83.8\%) & 71/463 (15.3\%) & 63/460 (13.7\%) \\
\bottomrule
\end{tabular}
}
}

\vspace{2pt}
\begin{minipage}{0.98\columnwidth}
\scriptsize
The correct reject rate is computed among unreliable feedback, the false reject rate among reliable feedback, and the share of false accepts among accepted feedback. Fix and Regression follow Table~\ref{tab:rq2-refinement-outcomes}: accepted feedback contributes its refined code, whereas rejected feedback keeps the original generated code. Results pool the three benchmarks; the judge is the workflow's own model.
\end{minipage}
\end{table}

Screening lowers both Fix and Regression rates in every combination. Explicit reasoning provides no consistent improvement and makes DeepSeek-V3.1 more permissive: its correct reject rate decreases from 142 of 368 unreliable EBT feedback instances (38.6\%) to 43 of 368 (11.7\%), and from 428 of 807 unreliable PBT feedback instances (53.0\%) to 258 of 807 (32.0\%).

\begin{rqanswerbox}
\textbf{Answer for RQ3:} Both LLM judge variants reject unreliable test-fail feedback more often than reliable feedback, but at least 67.0\% of the feedback they accept remains unreliable. Screening lowers Regression rates only together with Fix rates, and explicit reasoning provides no consistent improvement.
\end{rqanswerbox}

\section{Related Work}
\label{sec:related-work}

\subsection{Feedback-Guided Code Refinement}

LLM-based code refinement consumes feedback from several sources. CodeRL incorporates unit-test feedback~\cite{neurips22-coderl-le}, while Self-Edit executes the example tests supplied with the task~\cite{acl23-self-edit-zhang}. Self-Refine uses the model's own critique~\cite{neurips23-self-refine-madaan}, and Self-Debugging uses execution results and model explanations~\cite{iclr24-self-debugging-chen}. LDB checks intermediate runtime states~\cite{acl24-ldb-zhong}, whereas MGDebugger decomposes the program and debugs its subfunctions hierarchically~\cite{icse26-mgdebugger-shi}. Reflexion turns execution outcomes into verbal reflections and uses self-generated unit tests in its code experiments. Its analysis attributes the accuracy decrease on MBPP to generated tests that pass incorrect code~\cite{neurips23-reflexion-shinn}. Repair effectiveness depends on the source and quality of the feedback~\cite{iclr24-self-repair-olausson}. Test-suite-guided repair can also overfit its suite, passing it while breaking other behavior~\cite{fse15-repair-overfitting-smith}. In that setting, curated tests can be incomplete; an LLM-generated test can itself be wrong. For test-executing refinement workflows, a test failure serves as evidence of a code defect. We measure the reliability of the resulting test-fail feedback when the tests are LLM-generated.

\subsection{LLM-Generated Tests for Selection and Refinement}

Prior work uses generated tests both to select code and to guide refinement. For selection, CodeT executes generated tests across candidate programs and ranks groups of candidates that agree~\cite{iclr23-codet-chen}. B4 formalizes candidate selection when both the candidates and the tests are unreliable~\cite{ase24-b4-chen}. These selection methods aggregate execution outcomes across candidates and tests. By contrast, the studied refinement workflow acts on one test-fail feedback instance at a time, and our unit of measurement is that individual instance. For refinement, UTGen trains a test generator to reveal faults, and UTDebug aggregates multiple generated tests and validates edits against them~\cite{colm25-utgen-prasad}. PGS uses structurally minimal counterexamples to construct property-oriented feedback~\cite{icml26-pgs-he}. These studies primarily report the performance of selected or refined code rather than the reliability of each feedback instance. We instead measure the reliability of individual test-fail feedback instances and evaluate whether unreliable feedback can be screened before use.

\subsection{Quality of LLM-Generated Tests and Oracles}

A separate line of studies evaluates generated tests themselves~\cite{tse24-testpilot-schafer,fse24-chatunitest-chen,naacl25-testeval-wang}. Yuan et al. report compilation errors, execution failures, and incorrect assertions in ChatGPT-generated unit tests~\cite{fse24-chattester-yuan}. Generated test oracles have been evaluated for correctness and fault-detection strength~\cite{icse25-togll-hossain,ase25-test-oracles-molinelli}. Vikram et al. find that generated property-based tests are often invalid or unsound~\cite{arxiv24-property-tests-vikram}. Huang et al. show that incorrect code in the prompt degrades the accuracy of generated tests~\cite{icse26-incorrect-code-tests-huang}. The studied workflow generates every test from the task specification alone, so the unreliable feedback measured here is observed without exposing test generation to incorrect generated code. Closest to RQ1 and RQ2, Chen et al. show that test bias from self-generated tests can produce misleading feedback and weaken self-debugging~\cite{acl25-self-test-bias-chen}. These studies evaluate tests and oracles as artifacts or analyze test bias at the workflow level. We instead label each test-fail feedback instance by executing the same generated test against the reference code and relate that label to the outcome of the refinement attempt it guides.

\subsection{Judging Code and Tests Without a Reference}

LLM-as-a-judge is an established evaluation paradigm~\cite{neurips23-llm-judge-zheng} and has been studied for software-engineering tasks~\cite{issta25-llm-judge-wang}. CodeJudge evaluates the semantic correctness of generated code without relying on execution-based evaluation~\cite{emnlp24-codejudge-tong}. The Counterfeit Conundrum shows that models misjudge plausible but subtly incorrect code~\cite{acl24-counterfeit-gu}. CodeJudgeBench finds unit-test evaluation the most challenging of its three coding tasks and documents substantial robustness failures~\cite{acl26-codejudgebench-jiang}. These studies judge code, patches, or tests as artifacts. We instead ask whether an LLM judge can screen individual test-fail feedback instances before refinement and evaluate its screening decisions together with downstream refinement outcomes.

\medskip
\noindent
Prior work does not jointly measure the reliability of individual test-fail feedback instances, the outcomes of the refinements they guide, and whether those instances can be screened before use. This study evaluates these three elements within a single workflow.

\section{Threats to Validity}
\label{sec:threats}

\paragraph{Reliability Labels}
The reliability labels depend on the task specification and reference code: imperfections or ambiguity may cause a defensible generated test to be labeled unreliable (Section~\ref{sec:feedback-reliability}). Conversely, a PBT violated only on rare inputs may be labeled reliable when the reference execution finds no counterexample within its budget. Fix and Regression also depend on benchmark tests that may not cover every required behavior. The reported measures therefore reflect consistency with benchmark artifacts, not absolute correctness.

\paragraph{Task Difficulty}
Reliable and unreliable test-fail feedback are unevenly distributed across tasks, so task composition may confound RQ2. In the 96 combinations of task, model condition, and test type containing both labels for the same original generated code, the Fix rate is 42 of 95 attempts (44.2\%) under reliable feedback and 25 of 102 attempts (24.5\%) under unreliable feedback; Regression outcomes are too few to compare. The same difference in Fix rates remains within this subset, but task-level confounding is not eliminated.

\paragraph{Generalization}
The findings are limited to three end-to-end model conditions, the minimal single-round workflow of Section~\ref{sec:study-overview} with fixed zero-shot prompts, and function-level Python benchmarks. BigCodeBench uses a fixed random sample of 200 of its 1{,}140 tasks. Generalization to multi-round agentic workflows, other prompt designs, cross-model configurations, and broader domains such as the data-science code generation tasks in DS-1000 remains to be tested~\cite{icml23-ds1000-lai}.

\section{Conclusion}
\label{sec:conclusion}

This study examined whether test-execution feedback from LLM-generated tests can be trusted for code refinement across 742 tasks and three end-to-end model conditions.
The two feedback kinds differ sharply.
Test-pass feedback is mostly reliable, whereas test-fail feedback is mostly unreliable in every model condition and test type; the highest reliable share is 58 of 184 feedback instances (31.5\%).
This difference matters because only test-fail feedback guides refinement.
Refinement under reliable test-fail feedback has higher Fix rates and generally lower Regression rates than under unreliable test-fail feedback.
Under unreliable test-fail feedback, the highest Regression rate is 35 of 63 attempts (55.6\%).
An LLM judge provides limited protection.
Even in the condition with the lowest unreliable share, 73 of 109 test-fail feedback instances accepted by the judge (67.0\%) are unreliable.
Screening lowers Regression rates only together with Fix rates, and explicit reasoning provides no consistent improvement.
Failure of generated code on a generated test is an execution outcome, not by itself a diagnosis of a code defect.
Within the studied single-round workflow, feedback reliability therefore cannot be assumed when test-fail feedback is used to guide refinement.

\section*{Acknowledgment}
\noindent This work was supported by JSPS KAKENHI Grant Number JP26K25530.

\bibliographystyle{IEEEtran}
\bibliography{refs}

@inproceedings{acl23-self-edit-zhang,
    title = "Self-Edit: Fault-Aware Code Editor for Code Generation",
    author = "Zhang, Kechi  and
      Li, Zhuo  and
      Li, Jia  and
      Li, Ge  and
      Jin, Zhi",
    editor = "Rogers, Anna  and
      Boyd-Graber, Jordan  and
      Okazaki, Naoaki",
    booktitle = "Proceedings of the 61st Annual Meeting of the {A}ssociation for {C}omputational {L}inguistics (Volume 1: Long Papers)",
    month = jul,
    year = "2023",
    address = "Toronto, Canada",
    publisher = "Association for Computational Linguistics",
    url = "https://aclanthology.org/2023.acl-long.45/",
    doi = "10.18653/v1/2023.acl-long.45",
    pages = "769--787"
}

@inproceedings{acl24-counterfeit-gu,
    title = "The Counterfeit Conundrum: Can Code Language Models Grasp the Nuances of Their Incorrect Generations?",
    author = "Gu, Alex  and
      Li, Wen-Ding  and
      Jain, Naman  and
      Olausson, Theo  and
      Lee, Celine  and
      Sen, Koushik  and
      Solar-Lezama, Armando",
    editor = "Ku, Lun-Wei  and
      Martins, Andre  and
      Srikumar, Vivek",
    booktitle = "Findings of the {A}ssociation for {C}omputational {L}inguistics: {ACL} 2024",
    month = aug,
    year = "2024",
    address = "Bangkok, Thailand",
    publisher = "Association for Computational Linguistics",
    url = "https://aclanthology.org/2024.findings-acl.7/",
    doi = "10.18653/v1/2024.findings-acl.7",
    pages = "74--117"
}

@inproceedings{acl24-ldb-zhong,
    title = "Debug like a Human: A Large Language Model Debugger via Verifying Runtime Execution Step by Step",
    author = "Zhong, Li  and
      Wang, Zilong  and
      Shang, Jingbo",
    editor = "Ku, Lun-Wei  and
      Martins, Andre  and
      Srikumar, Vivek",
    booktitle = "Findings of the {A}ssociation for {C}omputational {L}inguistics: {ACL} 2024",
    month = aug,
    year = "2024",
    address = "Bangkok, Thailand",
    publisher = "Association for Computational Linguistics",
    url = "https://aclanthology.org/2024.findings-acl.49/",
    doi = "10.18653/v1/2024.findings-acl.49",
    pages = "851--870"
}

@inproceedings{acl25-self-test-bias-chen,
    title = "Revisit Self-Debugging with Self-Generated Tests for Code Generation",
    author = "Chen, Xiancai  and
      Tao, Zhengwei  and
      Zhang, Kechi  and
      Zhou, Changzhi  and
      Zhang, Xinyu  and
      Gu, Wanli  and
      He, Yuanpeng  and
      Zhang, Mengdi  and
      Cai, Xunliang  and
      Zhao, Haiyan  and
      Jin, Zhi",
    editor = "Che, Wanxiang  and
      Nabende, Joyce  and
      Shutova, Ekaterina  and
      Pilehvar, Mohammad Taher",
    booktitle = "Proceedings of the 63rd Annual Meeting of the {A}ssociation for {C}omputational {L}inguistics (Volume 1: Long Papers)",
    month = jul,
    year = "2025",
    address = "Vienna, Austria",
    publisher = "Association for Computational Linguistics",
    url = "https://aclanthology.org/2025.acl-long.881/",
    doi = "10.18653/v1/2025.acl-long.881",
    pages = "18003--18023",
    ISBN = "979-8-89176-251-0"
}

@inproceedings{acl26-codejudgebench-jiang,
    title = "{C}ode{J}udge{B}ench: Benchmarking {LLM}-as-a-Judge for Coding Tasks",
    author = "Jiang, Hongchao  and
      Chen, Yiming  and
      Cao, Yushi  and
      Lee, Hung-yi  and
      Tan, Robby T.",
    editor = "Liakata, Maria  and
      Moreira, Viviane P.  and
      Zhang, Jiajun  and
      Jurgens, David",
    booktitle = "Proceedings of the 64th Annual Meeting of the {A}ssociation for {C}omputational {L}inguistics (Volume 1: Long Papers)",
    month = jul,
    year = "2026",
    address = "San Diego, California, United States",
    publisher = "Association for Computational Linguistics",
    url = "https://aclanthology.org/2026.acl-long.888/",
    doi = "10.18653/v1/2026.acl-long.888",
    pages = "19416--19448",
    ISBN = "979-8-89176-390-6"
}

@misc{arxiv21-humaneval-chen,
      title={Evaluating Large Language Models Trained on Code}, 
      author={Mark Chen and Jerry Tworek and Heewoo Jun and Qiming Yuan and Henrique Ponde de Oliveira Pinto and Jared Kaplan and Harri Edwards and Yuri Burda and Nicholas Joseph and Greg Brockman and Alex Ray and Raul Puri and Gretchen Krueger and Michael Petrov and Heidy Khlaaf and Girish Sastry and Pamela Mishkin and Brooke Chan and Scott Gray and Nick Ryder and Mikhail Pavlov and Alethea Power and Lukasz Kaiser and Mohammad Bavarian and Clemens Winter and Philippe Tillet and Felipe Petroski Such and Dave Cummings and Matthias Plappert and Fotios Chantzis and Elizabeth Barnes and Ariel Herbert-Voss and William Hebgen Guss and Alex Nichol and Alex Paino and Nikolas Tezak and Jie Tang and Igor Babuschkin and Suchir Balaji and Shantanu Jain and William Saunders and Christopher Hesse and Andrew N. Carr and Jan Leike and Josh Achiam and Vedant Misra and Evan Morikawa and Alec Radford and Matthew Knight and Miles Brundage and Mira Murati and Katie Mayer and Peter Welinder and Bob McGrew and Dario Amodei and Sam McCandlish and Ilya Sutskever and Wojciech Zaremba},
      year={2021},
      eprint={2107.03374},
      archivePrefix={arXiv},
      primaryClass={cs.LG},
      url={https://arxiv.org/abs/2107.03374}, 
}

@misc{arxiv21-mbpp-austin,
      title={Program Synthesis with Large Language Models}, 
      author={Jacob Austin and Augustus Odena and Maxwell Nye and Maarten Bosma and Henryk Michalewski and David Dohan and Ellen Jiang and Carrie Cai and Michael Terry and Quoc Le and Charles Sutton},
      year={2021},
      eprint={2108.07732},
      archivePrefix={arXiv},
      primaryClass={cs.PL},
      url={https://arxiv.org/abs/2108.07732}, 
}

@misc{arxiv24-agentcoder-huang,
      title={AgentCoder: Multi-Agent-based Code Generation with Iterative Testing and Optimisation}, 
      author={Dong Huang and Jie M. Zhang and Michael Luck and Qingwen Bu and Yuhao Qing and Heming Cui},
      year={2024},
      eprint={2312.13010},
      archivePrefix={arXiv},
      primaryClass={cs.CL},
      url={https://arxiv.org/abs/2312.13010}, 
}

@misc{arxiv24-property-tests-vikram,
      title={Can Large Language Models Write Good Property-Based Tests?}, 
      author={Vasudev Vikram and Caroline Lemieux and Joshua Sunshine and Rohan Padhye},
      year={2024},
      eprint={2307.04346},
      archivePrefix={arXiv},
      primaryClass={cs.SE},
      url={https://arxiv.org/abs/2307.04346}, 
}

@misc{arxiv26-gpt5-system-card-singh,
      title={OpenAI GPT-5 System Card}, 
      author={Aaditya Singh and Adam Fry and Adam Perelman and Adam Tart and Adi Ganesh and Ahmed El-Kishky and Aidan McLaughlin and Aiden Low and AJ Ostrow and Akhila Ananthram and Akshay Nathan and Alan Luo and Alec Helyar and Aleksander Madry and Aleksandr Efremov and Aleksandra Spyra and Alex Baker-Whitcomb and Alex Beutel and Alex Karpenko and Alex Makelov and Alex Neitz and Alex Wei and Alexandra Barr and Alexandre Kirchmeyer and Alexey Ivanov and Alexi Christakis and Alistair Gillespie and Allison Tam and Ally Bennett and Alvin Wan and Alyssa Huang and Amy McDonald Sandjideh and Amy Yang and Ananya Kumar and Andre Saraiva and Andrea Vallone and Andrei Gheorghe and Andres Garcia Garcia and Andrew Braunstein and Andrew Liu and Andrew Schmidt and Andrey Mereskin and Andrey Mishchenko and Andy Applebaum and Andy Rogerson and Ann Rajan and Annie Wei and Anoop Kotha and Anubha Srivastava and Anushree Agrawal and Arun Vijayvergiya and Ashley Tyra and Ashvin Nair and Avi Nayak and Ben Eggers and Bessie Ji and Beth Hoover and Bill Chen and Blair Chen and Boaz Barak and Borys Minaiev and Botao Hao and Bowen Baker and Brad Lightcap and Brandon McKinzie and Brandon Wang and Brendan Quinn and Brian Fioca and Brian Hsu and Brian Yang and Brian Yu and Brian Zhang and Brittany Brenner and Callie Riggins Zetino and Cameron Raymond and Camillo Lugaresi and Carolina Paz and Cary Hudson and Cedric Whitney and Chak Li and Charles Chen and Charlotte Cole and Chelsea Voss and Chen Ding and Chen Shen and Chengdu Huang and Chris Colby and Chris Hallacy and Chris Koch and Chris Lu and Christina Kaplan and Christina Kim and CJ Minott-Henriques and Cliff Frey and Cody Yu and Coley Czarnecki and Colin Reid and Colin Wei and Cory Decareaux and Cristina Scheau and Cyril Zhang and Cyrus Forbes and Da Tang and Dakota Goldberg and Dan Roberts and Dana Palmie and Daniel Kappler and Daniel Levine and Daniel Wright and Dave Leo and David Lin and David Robinson and Declan Grabb and Derek Chen and Derek Lim and Derek Salama and Dibya Bhattacharjee and Dimitris Tsipras and Dinghua Li and Dingli Yu and DJ Strouse and Drew Williams and Dylan Hunn and Ed Bayes and Edwin Arbus and Ekin Akyurek and Elaine Ya Le and Elana Widmann and Eli Yani and Elizabeth Proehl and Enis Sert and Enoch Cheung and Eri Schwartz and Eric Han and Eric Jiang and Eric Mitchell and Eric Sigler and Eric Wallace and Erik Ritter and Erin Kavanaugh and Evan Mays and Evgenii Nikishin and Fangyuan Li and Felipe Petroski Such and Filipe de Avila Belbute Peres and Filippo Raso and Florent Bekerman and Foivos Tsimpourlas and Fotis Chantzis and Francis Song and Francis Zhang and Gaby Raila and Garrett McGrath and Gary Briggs and Gary Yang and Giambattista Parascandolo and Gildas Chabot and Grace Kim and Grace Zhao and Gregory Valiant and Guillaume Leclerc and Hadi Salman and Hanson Wang and Hao Sheng and Haoming Jiang and Haoyu Wang and Haozhun Jin and Harshit Sikchi and Heather Schmidt and Henry Aspegren and Honglin Chen and Huida Qiu and Hunter Lightman and Ian Covert and Ian Kivlichan and Ian Silber and Ian Sohl and Ibrahim Hammoud and Ignasi Clavera and Ikai Lan and Ilge Akkaya and Ilya Kostrikov and Irina Kofman and Isak Etinger and Ishaan Singal and Jackie Hehir and Jacob Huh and Jacqueline Pan and Jake Wilczynski and Jakub Pachocki and James Lee and James Quinn and Jamie Kiros and Janvi Kalra and Jasmyn Samaroo and Jason Wang and Jason Wolfe and Jay Chen and Jay Wang and Jean Harb and Jeffrey Han and Jeffrey Wang and Jennifer Zhao and Jeremy Chen and Jerene Yang and Jerry Tworek and Jesse Chand and Jessica Landon and Jessica Liang and Ji Lin and Jiancheng Liu and Jianfeng Wang and Jie Tang and Jihan Yin and Joanne Jang and Joel Morris and Joey Flynn and Johannes Ferstad and Johannes Heidecke and John Fishbein and John Hallman and Jonah Grant and Jonathan Chien and Jonathan Gordon and Jongsoo Park and Jordan Liss and Jos Kraaijeveld and Joseph Guay and Joseph Mo and Josh Lawson and Josh McGrath and Joshua Vendrow and Joy Jiao and Julian Lee and Julie Steele and Julie Wang and Junhua Mao and Kai Chen and Kai Hayashi and Kai Xiao and Kamyar Salahi and Kan Wu and Karan Sekhri and Karan Sharma and Karan Singhal and Karen Li and Kenny Nguyen and Keren Gu-Lemberg and Kevin King and Kevin Liu and Kevin Stone and Kevin Yu and Kristen Ying and Kristian Georgiev and Kristie Lim and Kushal Tirumala and Kyle Miller and Lama Ahmad and Larry Lv and Laura Clare and Laurance Fauconnet and Lauren Itow and Lauren Yang and Laurentia Romaniuk and Leah Anise and Lee Byron and Leher Pathak and Leon Maksin and Leyan Lo and Leyton Ho and Li Jing and Liang Wu and Liang Xiong and Lien Mamitsuka and Lin Yang and Lindsay McCallum and Lindsey Held and Liz Bourgeois and Logan Engstrom and Lorenz Kuhn and Louis Feuvrier and Lu Zhang and Lucas Switzer and Lukas Kondraciuk and Lukasz Kaiser and Manas Joglekar and Mandeep Singh and Mandip Shah and Manuka Stratta and Marcus Williams and Mark Chen and Mark Sun and Marselus Cayton and Martin Li and Marvin Zhang and Marwan Aljubeh and Matt Nichols and Matthew Haines and Max Schwarzer and Mayank Gupta and Meghan Shah and Melody Y. Guan and Melody Huang and Meng Dong and Mengqing Wang and Mia Glaese and Micah Carroll and Michael Lampe and Michael Malek and Michael Sharman and Michael Zhang and Michele Wang and Michelle Pokrass and Mihai Florian and Mikhail Pavlov and Miles Wang and Ming Chen and Mingxuan Wang and Minnia Feng and Mo Bavarian and Molly Lin and Moose Abdool and Mostafa Rohaninejad and Nacho Soto and Natalie Staudacher and Natan LaFontaine and Nathan Marwell and Nelson Liu and Nick Preston and Nick Turley and Nicklas Ansman and Nicole Blades and Nikil Pancha and Nikita Mikhaylin and Niko Felix and Nikunj Handa and Nishant Rai and Nitish Keskar and Noam Brown and Ofir Nachum and Oleg Boiko and Oleg Murk and Olivia Watkins and Oona Gleeson and Pamela Mishkin and Patryk Lesiewicz and Paul Baltescu and Pavel Belov and Peter Zhokhov and Philip Pronin and Phillip Guo and Phoebe Thacker and Qi Liu and Qiming Yuan and Qinghua Liu and Rachel Dias and Rachel Puckett and Rahul Arora and Ravi Teja Mullapudi and Raz Gaon and Reah Miyara and Rennie Song and Rishabh Aggarwal and RJ Marsan and Robel Yemiru and Robert Xiong and Rohan Kshirsagar and Rohan Nuttall and Roman Tsiupa and Ronen Eldan and Rose Wang and Roshan James and Roy Ziv and Rui Shu and Ruslan Nigmatullin and Saachi Jain and Saam Talaie and Sam Altman and Sam Arnesen and Sam Toizer and Sam Toyer and Samuel Miserendino and Sandhini Agarwal and Sarah Yoo and Savannah Heon and Scott Ethersmith and Sean Grove and Sean Taylor and Sebastien Bubeck and Sever Banesiu and Shaokyi Amdo and Shengjia Zhao and Sherwin Wu and Shibani Santurkar and Shiyu Zhao and Shraman Ray Chaudhuri and Shreyas Krishnaswamy and Shuaiqi and Xia and Shuyang Cheng and Shyamal Anadkat and Simón Posada Fishman and Simon Tobin and Siyuan Fu and Somay Jain and Song Mei and Sonya Egoian and Spencer Kim and Spug Golden and SQ Mah and Steph Lin and Stephen Imm and Steve Sharpe and Steve Yadlowsky and Sulman Choudhry and Sungwon Eum and Suvansh Sanjeev and Tabarak Khan and Tal Stramer and Tao Wang and Tao Xin and Tarun Gogineni and Taya Christianson and Ted Sanders and Tejal Patwardhan and Thomas Degry and Thomas Shadwell and Tianfu Fu and Tianshi Gao and Timur Garipov and Tina Sriskandarajah and Toki Sherbakov and Tomek Korbak and Tomer Kaftan and Tomo Hiratsuka and Tongzhou Wang and Tony Song and Tony Zhao and Troy Peterson and Val Kharitonov and Victoria Chernova and Vineet Kosaraju and Vishal Kuo and Vitchyr Pong and Vivek Verma and Vlad Petrov and Wanning Jiang and Weixing Zhang and Wenda Zhou and Wenlei Xie and Wenting Zhan and Wes McCabe and Will DePue and Will Ellsworth and Wulfie Bain and Wyatt Thompson and Xiangning Chen and Xiangyu Qi and Xin Xiang and Xinwei Shi and Yann Dubois and Yaodong Yu and Yara Khakbaz and Yifan Wu and Yilei Qian and Yin Tat Lee and Yinbo Chen and Yizhen Zhang and Yizhong Xiong and Yonglong Tian and Young Cha and Yu Bai and Yu Yang and Yuan Yuan and Yuanzhi Li and Yufeng Zhang and Yuguang Yang and Yujia Jin and Yun Jiang and Yunyun Wang and Yushi Wang and Yutian Liu and Zach Stubenvoll and Zehao Dou and Zheng Wu and Zhigang Wang},
      year={2026},
      eprint={2601.03267},
      archivePrefix={arXiv},
      primaryClass={cs.CL},
      url={https://arxiv.org/abs/2601.03267}, 
}

@inproceedings{ase24-b4-chen,
author = {Chen, Mouxiang and Liu, Zhongxin and Tao, He and Hong, Yusu and Lo, David and Xia, Xin and Sun, Jianling},
title = {B4: Towards Optimal Assessment of Plausible Code Solutions with Plausible Tests},
year = {2024},
isbn = {9798400712487},
publisher = {Association for Computing Machinery},
address = {New York, NY, USA},
url = {https://doi.org/10.1145/3691620.3695536},
doi = {10.1145/3691620.3695536},
booktitle = {Proceedings of the 39th IEEE/ACM International Conference on Automated Software Engineering},
pages = {1693–1705},
numpages = {13},
location = {Sacramento, CA, USA},
series = {ASE '24}
}

@INPROCEEDINGS{ase25-test-oracles-molinelli,
  author={Molinelli, Davide and Grazia, Luca Di and Martin-Lopez, Alberto and Ernst, Michael D. and Pezzè, Mauro},
  booktitle={2025 40th IEEE/ACM International Conference on Automated Software Engineering (ASE)}, 
  title={Do LLMs Generate Useful Test Oracles? An Empirical Study with an Unbiased Dataset}, 
  year={2025},
  volume={},
  number={},
  pages={278-290},
  doi={10.1109/ASE63991.2025.00031}}

@book{book16-software-testing-ammann, title={Introduction to Software Testing}, ISBN={9781316771273}, url={http://dx.doi.org/10.1017/9781316771273}, DOI={10.1017/9781316771273}, publisher={Cambridge University Press}, author={Ammann, Paul and Offutt, Jeff}, year={2016}, month=Dec }

@inproceedings{
colm25-utgen-prasad,
title={Learning to Generate Unit Tests for Automated Debugging},
author={Archiki Prasad and Elias Stengel-Eskin and Justin Chen and Zaid Khan and Mohit Bansal},
booktitle={Second Conference on Language Modeling},
year={2025},
url={https://openreview.net/forum?id=yeVBHPLXxi}
}

@inproceedings{emnlp23-g-eval-liu,
    title = "{G}-Eval: {NLG} Evaluation using {G}pt-4 with Better Human Alignment",
    author = "Liu, Yang  and
      Iter, Dan  and
      Xu, Yichong  and
      Wang, Shuohang  and
      Xu, Ruochen  and
      Zhu, Chenguang",
    editor = "Bouamor, Houda  and
      Pino, Juan  and
      Bali, Kalika",
    booktitle = "Proceedings of the 2023 Conference on Empirical Methods in Natural Language Processing",
    month = dec,
    year = "2023",
    address = "Singapore",
    publisher = "Association for Computational Linguistics",
    url = "https://aclanthology.org/2023.emnlp-main.153/",
    doi = "10.18653/v1/2023.emnlp-main.153",
    pages = "2511--2522"
}

@inproceedings{emnlp24-codejudge-tong,
    title = "{C}ode{J}udge: Evaluating Code Generation with Large Language Models",
    author = "Tong, Weixi  and
      Zhang, Tianyi",
    editor = "Al-Onaizan, Yaser  and
      Bansal, Mohit  and
      Chen, Yun-Nung",
    booktitle = "Proceedings of the 2024 Conference on Empirical Methods in Natural Language Processing",
    month = nov,
    year = "2024",
    address = "Miami, Florida, USA",
    publisher = "Association for Computational Linguistics",
    url = "https://aclanthology.org/2024.emnlp-main.1118/",
    doi = "10.18653/v1/2024.emnlp-main.1118",
    pages = "20032--20051"
}

@inproceedings{fse15-repair-overfitting-smith,
author = {Smith, Edward K. and Barr, Earl T. and Le Goues, Claire and Brun, Yuriy},
title = {Is the cure worse than the disease? overfitting in automated program repair},
year = {2015},
isbn = {9781450336758},
publisher = {Association for Computing Machinery},
address = {New York, NY, USA},
url = {https://doi.org/10.1145/2786805.2786825},
doi = {10.1145/2786805.2786825},
booktitle = {Proceedings of the 2015 10th Joint Meeting on Foundations of Software Engineering},
pages = {532–543},
numpages = {12},
location = {Bergamo, Italy},
series = {ESEC/FSE 2015}
}

@article{fse24-chattester-yuan,
author = {Yuan, Zhiqiang and Liu, Mingwei and Ding, Shiji and Wang, Kaixin and Chen, Yixuan and Peng, Xin and Lou, Yiling},
title = {Evaluating and Improving ChatGPT for Unit Test Generation},
year = {2024},
issue_date = {July 2024},
publisher = {Association for Computing Machinery},
address = {New York, NY, USA},
volume = {1},
number = {FSE},
url = {https://doi.org/10.1145/3660783},
doi = {10.1145/3660783},
journal = {Proc. ACM Softw. Eng.},
month = jul,
articleno = {76},
numpages = {24}
}

@inproceedings{fse24-chatunitest-chen,
author = {Chen, Yinghao and Hu, Zehao and Zhi, Chen and Han, Junxiao and Deng, Shuiguang and Yin, Jianwei},
title = {ChatUniTest: A Framework for LLM-Based Test Generation},
year = {2024},
isbn = {9798400706585},
publisher = {Association for Computing Machinery},
address = {New York, NY, USA},
url = {https://doi.org/10.1145/3663529.3663801},
doi = {10.1145/3663529.3663801},
booktitle = {Companion Proceedings of the 32nd ACM International Conference on the Foundations of Software Engineering},
pages = {572–576},
numpages = {5},
location = {Porto de Galinhas, Brazil},
series = {FSE 2024}
}

@inproceedings{icfp00-quickcheck-claessen,
author = {Claessen, Koen and Hughes, John},
title = {QuickCheck: a lightweight tool for random testing of Haskell programs},
year = {2000},
isbn = {1581132026},
publisher = {Association for Computing Machinery},
address = {New York, NY, USA},
url = {https://doi.org/10.1145/351240.351266},
doi = {10.1145/351240.351266},
booktitle = {Proceedings of the Fifth ACM SIGPLAN International Conference on Functional Programming},
pages = {268–279},
numpages = {12},
series = {ICFP '00}
}

@inproceedings{
iclr23-codet-chen,
title={CodeT:  Code Generation with Generated Tests},
author={Bei Chen and Fengji Zhang and Anh Nguyen and Daoguang Zan and Zeqi Lin and Jian-Guang Lou and Weizhu Chen},
booktitle={The Eleventh International Conference on Learning Representations },
year={2023},
url={https://openreview.net/forum?id=ktrw68Cmu9c}
}

@inproceedings{iclr24-self-debugging-chen,
 author = {Chen, Xinyun and Lin, Maxwell and Schaerli, Nathanael and Zhou, Denny},
 booktitle = {International Conference on Learning Representations},
 editor = {B. Kim and Y. Yue and S. Chaudhuri and K. Fragkiadaki and M. Khan and Y. Sun},
 pages = {8746--8825},
 title = {Teaching Large Language Models to Self-Debug},
 url = {https://proceedings.iclr.cc/paper_files/paper/2024/file/2460396f2d0d421885997dd1612ac56b-Paper-Conference.pdf},
 volume = {2024},
 year = {2024}
}

@inproceedings{iclr24-self-repair-olausson,
 author = {Olausson, Theo X. and Inala, Jeevana Priya and Wang, Chenglong and Gao, Jianfeng and Solar-Lezama, Armando},
 booktitle = {International Conference on Learning Representations},
 editor = {B. Kim and Y. Yue and S. Chaudhuri and K. Fragkiadaki and M. Khan and Y. Sun},
 pages = {36545--36593},
 title = {Is Self-Repair a Silver Bullet for Code Generation?},
 url = {https://proceedings.iclr.cc/paper_files/paper/2024/file/9ddc141bdbf9d1db510cefff56c586ad-Paper-Conference.pdf},
 volume = {2024},
 year = {2024}
}

@inproceedings{iclr25-bigcodebench-zhuo,
 author = {Zhuo, Terry Yue and Vu, Minh Chien and Chim, Jenny and Hu, Han and Yu, Wenhao and Widyasari, Ratnadira and Yusuf, Imam Nur Bani and Zhan, Haolan and He, Junda and Paul, Indraneil and Brunner, Simon and GONG, Chen and Hoang, James and Zebaze, Armel and Hong, Xiaoheng and Li, Wen-Ding and Kaddour, Jean and Xu, Ming and Zhang, Zhihan and Yadav, Prateek and Jain, Naman and Gu, Alex and Cheng, Zhoujun and Liu, Jiawei and Liu, Qian and Wang, Zijian and Hui, Binyuan and Muennighoff, Niklas and Lo, David and Fried, Daniel and Du, Xiaoning and de Vries, Harm  and Von Werra, Leandro},
 booktitle = {International Conference on Learning Representations},
 editor = {Y. Yue and A. Garg and N. Peng and F. Sha and R. Yu},
 pages = {66602--66656},
 title = {BigCodeBench: Benchmarking Code Generation with Diverse Function Calls and Complex Instructions},
 url = {https://proceedings.iclr.cc/paper_files/paper/2025/file/a6a90bcc2aa470c3871b2d39a67d26e8-Paper-Conference.pdf},
 volume = {2025},
 year = {2025}
}

@InProceedings{icml23-ds1000-lai,
  title = 	 {{DS}-1000: A Natural and Reliable Benchmark for Data Science Code Generation},
  author =       {Lai, Yuhang and Li, Chengxi and Wang, Yiming and Zhang, Tianyi and Zhong, Ruiqi and Zettlemoyer, Luke and Yih, Wen-Tau and Fried, Daniel and Wang, Sida and Yu, Tao},
  booktitle = 	 {Proceedings of the 40th International Conference on Machine Learning},
  pages = 	 {18319--18345},
  year = 	 {2023},
  editor = 	 {Krause, Andreas and Brunskill, Emma and Cho, Kyunghyun and Engelhardt, Barbara and Sabato, Sivan and Scarlett, Jonathan},
  volume = 	 {202},
  series = 	 {Proceedings of Machine Learning Research},
  month = 	 {23--29 Jul},
  publisher =    {PMLR},
  url = 	 {https://proceedings.mlr.press/v202/lai23b.html}
}

@InProceedings{icml26-pgs-he,
  title = 	 {{PGS}: Effective {LLM} Code Refinement via Property-Oriented and Structurally Minimal Feedback},
  author =       {He, Lehan and Chen, Zeren and Zhang, Zhe and Gao, Xiang and Sheng, Lu},
  booktitle = 	 {Proceedings of the 43rd International Conference on Machine Learning},
  pages = 	 {41125--41150},
  year = 	 {2026},
  editor = 	 {Zhang, Tong and Dudik, Miroslav and Jaggi, Martin and Agarwal, Alekh and Li, Sharon and Schuurmans, Dale and Zhu, Jerry and Berkenkamp, Felix and Dong, Hanze and Bietti, Alberto},
  volume = 	 {306},
  series = 	 {Proceedings of Machine Learning Research},
  month = 	 {06--11 Jul},
  publisher =    {PMLR},
  url = 	 {https://proceedings.mlr.press/v306/he26d.html}
}

@INPROCEEDINGS{icse25-togll-hossain,
  author={Hossain, Soneya Binta and Dwyer, Matthew B.},
  booktitle={2025 IEEE/ACM 47th International Conference on Software Engineering (ICSE)}, 
  title={TOGLL: Correct and Strong Test Oracle Generation with LLMS}, 
  year={2025},
  volume={},
  number={},
  pages={1475-1487},
  doi={10.1109/ICSE55347.2025.00098}}

@inproceedings{icse26-incorrect-code-tests-huang,
author = {Huang, Dong and Zhang, Jie M. and Harman, Mark and Du, Mingzhe and Cui, Heming},
title = {Measuring the Influence of Incorrect Code on Test Generation},
year = {2026},
isbn = {9798400720253},
publisher = {Association for Computing Machinery},
address = {New York, NY, USA},
url = {https://doi.org/10.1145/3744916.3764532},
doi = {10.1145/3744916.3764532},
booktitle = {Proceedings of the 2026 IEEE/ACM 48th International Conference on Software Engineering},
pages = {156–168},
numpages = {13},
location = {Rio de Janeiro, Brazil},
series = {ICSE '26}
}

@inproceedings{icse26-mgdebugger-shi,
author = {Shi, Yuling and Wang, Songsong and Wan, Chengcheng and Wang, Min and Gu, Xiaodong},
title = {From Code to Correctness: Closing the Last Mile of Code Generation with Hierarchical Debugging},
year = {2026},
isbn = {9798400720253},
publisher = {Association for Computing Machinery},
address = {New York, NY, USA},
url = {https://doi.org/10.1145/3744916.3773255},
doi = {10.1145/3744916.3773255},
booktitle = {Proceedings of the 2026 IEEE/ACM 48th International Conference on Software Engineering},
pages = {919–931},
numpages = {13},
location = {Rio de Janeiro, Brazil},
series = {ICSE '26}
}

@article{issta25-llm-judge-wang,
author = {Wang, Ruiqi and Guo, Jiyu and Gao, Cuiyun and Fan, Guodong and Chong, Chun Yong and Xia, Xin},
title = {Can LLMs Replace Human Evaluators? An Empirical Study of LLM-as-a-Judge in Software Engineering},
year = {2025},
issue_date = {July 2025},
publisher = {Association for Computing Machinery},
address = {New York, NY, USA},
volume = {2},
number = {ISSTA},
url = {https://doi.org/10.1145/3728963},
doi = {10.1145/3728963},
journal = {Proc. ACM Softw. Eng.},
month = jun,
articleno = {ISSTA086},
numpages = {23}
}

@article{joss19-hypothesis-maciver, doi = {10.21105/joss.01891}, url = {https://doi.org/10.21105/joss.01891}, year = {2019}, publisher = {The Open Journal}, volume = {4}, number = {43}, pages = {1891}, author = {MacIver, David R. and Hatfield-Dodds, Zac and Contributors, Many Other}, title = {Hypothesis: A new approach to property-based testing}, journal = {Journal of Open Source Software} }

@inproceedings{naacl25-testeval-wang,
    title = "{TestEval}: Benchmarking Large Language Models for Test Case Generation",
    author = "Wang, Wenhan  and
      Yang, Chenyuan  and
      Wang, Zhijie  and
      Huang, Yuheng  and
      Chu, Zhaoyang  and
      Song, Da  and
      Zhang, Lingming  and
      Chen, An Ran  and
      Ma, Lei",
    editor = "Chiruzzo, Luis  and
      Ritter, Alan  and
      Wang, Lu",
    booktitle = "Findings of the {A}ssociation for {C}omputational {L}inguistics: {NAACL} 2025",
    month = apr,
    year = "2025",
    address = "Albuquerque, New Mexico",
    publisher = "Association for Computational Linguistics",
    url = "https://aclanthology.org/2025.findings-naacl.197/",
    doi = "10.18653/v1/2025.findings-naacl.197",
    pages = "3547--3562",
    ISBN = "979-8-89176-195-7"
}

@inproceedings{neurips22-chain-of-thought-wei,
 author = {Wei, Jason and Wang, Xuezhi and Schuurmans, Dale and Bosma, Maarten and ichter, brian and Xia, Fei and Chi, Ed and Le, Quoc V and Zhou, Denny},
 booktitle = {Advances in Neural Information Processing Systems},
 doi = {10.52202/068431-1800},
 editor = {S. Koyejo and S. Mohamed and A. Agarwal and D. Belgrave and K. Cho and A. Oh},
 pages = {24824--24837},
 publisher = {Curran Associates, Inc.},
 title = {Chain-of-Thought Prompting Elicits Reasoning in Large Language Models},
 url = {https://proceedings.neurips.cc/paper_files/paper/2022/file/9d5609613524ecf4f15af0f7b31abca4-Paper-Conference.pdf},
 volume = {35},
 year = {2022}
}

@inproceedings{neurips22-coderl-le,
 author = {Le, Hung and Wang, Yue and Gotmare, Akhilesh Deepak and Savarese, Silvio and Hoi, Steven Chu Hong},
 booktitle = {Advances in Neural Information Processing Systems},
 doi = {10.52202/068431-1549},
 editor = {S. Koyejo and S. Mohamed and A. Agarwal and D. Belgrave and K. Cho and A. Oh},
 pages = {21314--21328},
 publisher = {Curran Associates, Inc.},
 title = {CodeRL: Mastering Code Generation through Pretrained Models and Deep Reinforcement Learning},
 url = {https://proceedings.neurips.cc/paper_files/paper/2022/file/8636419dea1aa9fbd25fc4248e702da4-Paper-Conference.pdf},
 volume = {35},
 year = {2022}
}

@inproceedings{neurips23-evalplus-liu,
 author = {Liu, Jiawei and Xia, Chunqiu Steven and Wang, Yuyao and ZHANG, LINGMING},
 booktitle = {Advances in Neural Information Processing Systems},
 doi = {10.52202/075280-0943},
 editor = {A. Oh and T. Naumann and A. Globerson and K. Saenko and M. Hardt and S. Levine},
 pages = {21558--21572},
 publisher = {Curran Associates, Inc.},
 title = {Is Your Code Generated by ChatGPT Really Correct? Rigorous Evaluation of Large Language Models for Code Generation},
 url = {https://proceedings.neurips.cc/paper_files/paper/2023/file/43e9d647ccd3e4b7b5baab53f0368686-Paper-Conference.pdf},
 volume = {36},
 year = {2023}
}

@inproceedings{neurips23-llm-judge-zheng,
 author = {Zheng, Lianmin and Chiang, Wei-Lin and Sheng, Ying and Zhuang, Siyuan and Wu, Zhanghao and Zhuang, Yonghao and Lin, Zi and Li, Zhuohan and Li, Dacheng and Xing, Eric and Zhang, Hao and Gonzalez, Joseph and Stoica, Ion},
 booktitle = {Advances in Neural Information Processing Systems},
 doi = {10.52202/075280-2020},
 editor = {A. Oh and T. Naumann and A. Globerson and K. Saenko and M. Hardt and S. Levine},
 pages = {46595--46623},
 publisher = {Curran Associates, Inc.},
 title = {Judging LLM-as-a-Judge with MT-Bench and Chatbot Arena},
 url = {https://proceedings.neurips.cc/paper_files/paper/2023/file/91f18a1287b398d378ef22505bf41832-Paper-Datasets_and_Benchmarks.pdf},
 volume = {36},
 year = {2023}
}

@inproceedings{neurips23-reflexion-shinn,
 author = {Shinn, Noah and Cassano, Federico and Gopinath, Ashwin and Narasimhan, Karthik and Yao, Shunyu},
 booktitle = {Advances in Neural Information Processing Systems},
 doi = {10.52202/075280-0377},
 editor = {A. Oh and T. Naumann and A. Globerson and K. Saenko and M. Hardt and S. Levine},
 pages = {8634--8652},
 publisher = {Curran Associates, Inc.},
 title = {Reflexion: language agents with verbal reinforcement learning},
 url = {https://proceedings.neurips.cc/paper_files/paper/2023/file/1b44b878bb782e6954cd888628510e90-Paper-Conference.pdf},
 volume = {36},
 year = {2023}
}

@inproceedings{neurips23-self-refine-madaan,
 author = {Madaan, Aman and Tandon, Niket and Gupta, Prakhar and Hallinan, Skyler and Gao, Luyu and Wiegreffe, Sarah and Alon, Uri and Dziri, Nouha and Prabhumoye, Shrimai and Yang, Yiming and Gupta, Shashank and Majumder, Bodhisattwa Prasad and Hermann, Katherine and Welleck, Sean and Yazdanbakhsh, Amir and Clark, Peter},
 booktitle = {Advances in Neural Information Processing Systems},
 doi = {10.52202/075280-2019},
 editor = {A. Oh and T. Naumann and A. Globerson and K. Saenko and M. Hardt and S. Levine},
 pages = {46534--46594},
 publisher = {Curran Associates, Inc.},
 title = {Self-Refine: Iterative Refinement with Self-Feedback},
 url = {https://proceedings.neurips.cc/paper_files/paper/2023/file/91edff07232fb1b55a505a9e9f6c0ff3-Paper-Conference.pdf},
 volume = {36},
 year = {2023}
}

@inproceedings{neurips24-ledex-jiang,
 author = {Jiang, Nan and Li, Xiaopeng and Wang, Shiqi and Zhou, Qiang and Hossain, Soneya Binta and Ray, Baishakhi and Kumar, Varun and Ma, Xiaofei and Deoras, Anoop},
 booktitle = {Advances in Neural Information Processing Systems},
 doi = {10.52202/079017-1120},
 editor = {A. Globerson and L. Mackey and D. Belgrave and A. Fan and U. Paquet and J. Tomczak and C. Zhang},
 pages = {35517--35543},
 publisher = {Curran Associates, Inc.},
 title = {LeDex: Training LLMs to Better Self-Debug and Explain Code},
 url = {https://proceedings.neurips.cc/paper_files/paper/2024/file/3ea832724870c700f0a03c665572e2a9-Paper-Conference.pdf},
 volume = {37},
 year = {2024}
}

@inproceedings{neurips25-cure-wang,
 author = {Wang, Yinjie and Yang, Ling and Tian, Ye and Shen, Ke and Wang, Mengdi},
 booktitle = {Advances in Neural Information Processing Systems},
 doi = {10.52202/085713-4809},
 editor = {D. Belgrave and C. Zhang and H. Lin and R. Pascanu and P. Koniusz and M. Ghassemi and N. Chen},
 pages = {143630--143664},
 publisher = {Curran Associates, Inc.},
 title = {Co-Evolving LLM Coder and Unit Tester via Reinforcement Learning},
 url = {https://proceedings.neurips.cc/paper_files/paper/2025/file/d38653cdaa8e992549e1e9e1621610d7-Paper-Conference.pdf},
 volume = {38, Main Conference},
 year = {2025}
}

@misc{report26-claude-sonnet5-anthropic,
  title={Claude Sonnet 5 System Card},
  author={Anthropic},
  year={2026},
  url={https://www-cdn.anthropic.com/480e0bb54327b9622282e9c39a83a4f490ed377e/Claude%20Sonnet%205%20System%20Card.pdf}
}

@article{tosem24-llm-se-survey-hou,
author = {Hou, Xinyi and Zhao, Yanjie and Liu, Yue and Yang, Zhou and Wang, Kailong and Li, Li and Luo, Xiapu and Lo, David and Grundy, John and Wang, Haoyu},
title = {Large Language Models for Software Engineering: A Systematic Literature Review},
year = {2024},
issue_date = {November 2024},
publisher = {Association for Computing Machinery},
address = {New York, NY, USA},
volume = {33},
number = {8},
issn = {1049-331X},
url = {https://doi.org/10.1145/3695988},
doi = {10.1145/3695988},
journal = {ACM Trans. Softw. Eng. Methodol.},
month = dec,
articleno = {220},
numpages = {79}
}

@ARTICLE{tse15-oracle-survey-barr,
  author={Barr, Earl T. and Harman, Mark and McMinn, Phil and Shahbaz, Muzammil and Yoo, Shin},
  journal={IEEE Transactions on Software Engineering}, 
  title={The Oracle Problem in Software Testing: A Survey}, 
  year={2015},
  volume={41},
  number={5},
  pages={507-525},
  doi={10.1109/TSE.2014.2372785}}

@ARTICLE{tse24-testpilot-schafer,
  author={Schäfer, Max and Nadi, Sarah and Eghbali, Aryaz and Tip, Frank},
  journal={IEEE Transactions on Software Engineering}, 
  title={An Empirical Evaluation of Using Large Language Models for Automated Unit Test Generation}, 
  year={2024},
  volume={50},
  number={1},
  pages={85-105},
  doi={10.1109/TSE.2023.3334955}}

@misc{webnd-deepseek-v31-aws,
  title={DeepSeek-{V3.1}},
  author={{Amazon Web Services}},
  year={2025},
  howpublished={Amazon Bedrock User Guide},
  url={https://docs.aws.amazon.com/bedrock/latest/userguide/model-card-deepseek-deepseek-v3-1.html}
}

\end{document}